\UseRawInputEncoding
\documentclass[%
 reprint,
superscriptaddress,
nobalancelastpage,
nofootinbib,
altaffilsymbol,
 amsmath,amssymb,
 aps,
 prx,
floatfix,
]{revtex4-2}
\usepackage[utf8]{inputenc}
\ifdefined\DeclareUnicodeCharacter
\DeclareUnicodeCharacter{0301}{\'{}}
\fi

\usepackage[english]{babel}

\usepackage{graphicx}
\usepackage{dcolumn}
\usepackage{bm}
\usepackage{wrapfig} 
\usepackage{float}

\usepackage{xurl}
\usepackage{hyperref}

\usepackage{xcolor}

\usepackage{lineno}

\newcommand{\crossdocref}[1]{\csname arxivref@#1\endcsname}
\expandafter\def\csname arxivref@SI-Sec:ATM\endcsname{III}
\expandafter\def\csname arxivref@SI-Sec:Calculations\endcsname{VII}
\expandafter\def\csname arxivref@SI-Sec:Gauss\endcsname{I}
\expandafter\def\csname arxivref@SI-Sec:MD simulations\endcsname{VI}
\expandafter\def\csname arxivref@SI-Sec:Sidebands\endcsname{V}
\expandafter\def\csname arxivref@SI-Sec:error\endcsname{IV}
\expandafter\def\csname arxivref@SI-Sec:isonitrile\endcsname{VIII}
\expandafter\def\csname arxivref@SI-fig:comparison_internal_energy\endcsname{S10}
\expandafter\def\csname arxivref@SI-fig:trXAS L2\endcsname{S14}

\begin{document}
\selectlanguage{english}



\title{Tracking Competing Pathways in Ultrafast Isomerization of a Molecular Cation with Time-Resolved X-ray Spectroscopy}

\newcommand{\UConn}{Department of Physics, University of Connecticut, Storrs, Connecticut 06269, USA}
\newcommand{\UAM}{Departamento de Química, Universidad Autónoma de Madrid, 28049 Madrid, Spain}
\newcommand{\Pulse}{Stanford PULSE Institute, SLAC National Accelerator Laboratory, Menlo Park, CA, USA}
\newcommand{\LCLS}{Linac Coherent Light Source, SLAC National Accelerator
Laboratory, Menlo Park, CA, USA}
\newcommand{\SU}{Department of Applied Physics, Stanford University, Stanford, CA, USA}
\newcommand{\SUC}{Department of Chemistry, Stanford University, Stanford, CA, USA}
\newcommand{\KSU}{J.R. Macdonald Laboratory, Kansas State University, Manhattan, Kansas, USA}
\newcommand{\UAMC}{Institute for Advanced Research in Chemistry (IAdChem), Universidad Autónoma de Madrid, 28049 Madrid, Spain}
\newcommand{\UACond}{Condensed Matter Physics Center (IFIMAC), Universidad Autónoma de Madrid, 28049 Madrid, Spain}
\newcommand{\IM}{Instituto Madrileño de Estudios Avanzados en Nanociencia (IMDEA-Nano), 28049 Madrid, Spain}
\newcommand{\ASU}{Biodesign Institute, Arizona State University, Tempe, Arizona}

\def\thefootnote{*}\footnotetext{These authors contributed equally to this work.}
\def\thefootnote{\dag}\footnotetext{Contact author: cameron.brady@uconn.edu}
\def\thefootnote{\ddag}\footnotetext{Contact author: abraham.alen@uam.es}
\def\thefootnote{\P}\footnotetext{Contact author: aaron.laforge@asu.edu}
\def\thefootnote{\pounds}\footnotetext{Contact author: fernando.martin@uam.es}
\def\thefootnote{\S}\footnotetext{Contact author: nora.berrah@uconn.edu}

\author{Cameron Brady$^{*,\dag}$}
\affiliation{\UConn}

\author{Alen Binu Abraham$^{*,\ddag}$}
\affiliation{\UAM}

\author{Aaron C. Laforge$^\P$}
\affiliation{\UConn}
\affiliation{\ASU}

\author{Stefano M. Cavaletto}
\affiliation{\UAM}

\author{Emily Thierstein}
\affiliation{\Pulse}
\affiliation{\LCLS}
\affiliation{\SU}

\author{Sandra Beauvarlet}
\affiliation{\UConn}
\affiliation{\Pulse}

\author{John T. Walters}
\affiliation{\Pulse}
\affiliation{\LCLS}
\affiliation{\SUC}

\author{Kurtis Borne}
\affiliation{\LCLS}
\affiliation{\KSU}

\author{Razib Obaid}
\affiliation{\LCLS}

\author{Mathew Britton}
\affiliation{\Pulse}
\affiliation{\LCLS}

\author{Erik Isele}
\affiliation{\Pulse}
\affiliation{\LCLS}
\affiliation{\SU}

\author{Jun Wang}
\affiliation{\Pulse}
\affiliation{\LCLS}
\affiliation{\SU}

\author{Vyacheslav Leshchenko}
\affiliation{\LCLS}

\author{Xiang Li}
\affiliation{\LCLS}

\author{Amanda Shackelford}
\affiliation{\LCLS}

\author{James P. Cryan}
\affiliation{\Pulse}
\affiliation{\LCLS}

\author{Sergio Díaz-Tendero}
\affiliation{\UAM}
\affiliation{\UAMC}
\affiliation{\UACond}

\author{Taran Driver}
\affiliation{\Pulse}
\affiliation{\LCLS}

\author{Fernando Martín$^\pounds$}
\affiliation{\UAM}
\affiliation{\IM}

\author{Nora Berrah$^\S$}
\affiliation{\UConn}

\date{December 17, 2026}


\begin{abstract}
Photoinduced ultrafast structural rearrangements in molecular systems remain difficult to observe because transient isomers often evolve on femtosecond timescales with identical spectral signatures. Here, we combine time-resolved x-ray absorption and photoelectron spectroscopy using an x-ray free-electron laser with ab initio molecular dynamics and multireference electronic-structure calculations to follow the isomerization dynamics of the acetonitrile cation directly. The measurements resolve signatures of the complex rearrangement pathways of acetonitrile, including single-hydrogen migration and a transient triangular structure within the first few hundred femtoseconds, as well as implicit evidence of a structure where the carbon and nitrogen have swapped positions. Comparison with theory enables the assignment of the observed spectral features to specific isomers. This work demonstrates the unique ability of element-specific x-ray absorption, which was found to provide substantially greater sensitivity to molecular structure than x-ray photoelectron spectroscopy for distinguishing competing isomerization pathways. These results establish time-resolved x-ray absorption spectroscopy as a powerful probe of ultrafast structural dynamics in molecular cations.
\end{abstract}


\maketitle

\section{Introduction}

Photoinduced isomerization is a fundamental process in which a molecule maintains the same molecular composition while undergoing structural changes and alterations in its bond arrangements. Following excitation/ionization, a molecule can traverse the potential-energy surface on femtosecond timescales, accessing short-lived, intermediate structures. 
Observation and understanding of these short-lived isomerization pathways are essential for many biological and chemical processes that occur naturally, including the basis for vision~\cite{Schoenlein_1991, Wolf_2019} and light-driven materials~\cite{Just-Baringo_2021, Carling_2009}. Isomerization processes can also include various transformations, such as single- and double-hydrogen migrations, in which hydrogen atoms shift to different positions within the molecule~\cite{Levine_2007, Mishra_2024, Kling_2019, Frese_2025, Ibrahim_2014, Hishikawa_2007, Severt_2024, Castrovilli_2018, Miyasaka_2026}.

\begin{figure*}[htb!]
\includegraphics[width=1\textwidth]{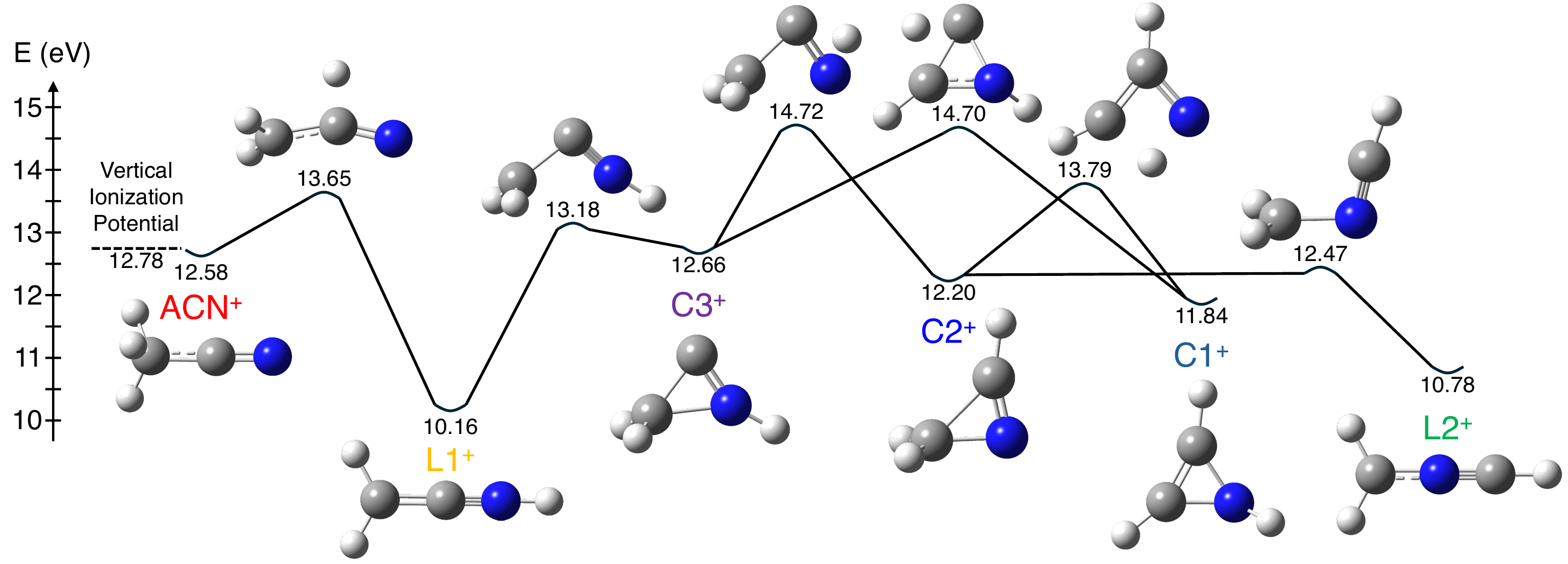}
\caption{\label{fig:PES}Schematic potential energy surface (PES) of the ground state of singly ionized acetonitrile, adapted and extended from Ref.~\cite{McDonnell_2020}. Geometries and relative energies have been recomputed at the MP2/aug-cc-pVTZ level of theory and are referred to the neutral ground-state acetonitrile molecule. The figure highlights the pathways involved in acetonitrile's photoinduced isomerization, alongside the most relevant isomeric geometries and transient states. A strong-field infrared (IR) pump pulse initiates the dynamics by multi-photon ionization of neutral acetonitrile molecules from their equilibrium geometry, with a vertical ionization potential of 12.78~eV. ACN$^{+}$ here denotes the geometry associated with the local minimum of the potential energy surface (PES) for singly ionized acetonitrile. Pump-generated ACN$^{+}$ then needs to overcome an initial energy barrier to undergo the first isomerization step, reaching the linear geometry L1$^{+}$ via a single hydrogen migration from the C to the N site. With sufficient energy, acetonitrile's isomerization can then proceed through distinct triangle geometries, here denoted by C3$^{+}$, C2$^{+}$, and C1$^{+}$, involving double hydrogen migration. Notably, C2$^{+}$ can undergo further isomerization, eventually leading to the formation of the linear geometry L2$^{+}$, or isonitrile, where the position of the N and C atoms is interchanged compared to L1$^{+}$.}
\end{figure*}

Molecules that undergo H-migration can also result in the formation of more complex and unique structures. 
This complex structural reorganization is exemplified by the isomerization of acetonitrile following ionization by an intense infrared~(IR) pulse. 
Although acetonitrile's equilibrium geometry is a simple linear chain consisting of a methyl group bonded to a cyano group $(\mathrm{CH_3{-}C\equiv N})$, strong-field ionization is theoretically predicted to drive the cation molecule through a complex isomerization process.
The isomerization pathway moves from a linear to a triangular arrangement, and the pathway involves the carbon and nitrogen swapping positions~\cite{McDonnell_2020}. 
Various conformational isomers and their ionization potential are shown in Fig.~\ref{fig:PES}:
Starting from the equilibrium geometry of the ground-state molecule~(ACN$^{+}$), potential minima are found near a single-hydrogen migration configuration (L1$^{+}$), and three triangular structures, (C1$^{+}$), (C2$^{+}$), and (C3$^{+}$), as well as the isonitrile structure (L2$^{+}$). 
Identifying these structural motifs experimentally remains challenging because competing pathways often produce short-lived structures with similar electronic configurations and spectroscopic features, requiring probes that combine femtosecond temporal resolution with sensitivity to the evolving bond arrangement.

A common method to probe laser-induced isomerization reactions is Coulomb explosion imaging~(CEI)~\cite{Mishra_2024, Kling_2019, Frese_2025, Mishra_2022, Boll_2022, Borne_2026, Green_2025, Vager_1989}. 
For the case of acetonitrile, previous CEI experiments employed multiphoton ionization with IR laser pulses for both the pump and the probe pulses, studying both doubly charged~\cite{Diaz_tendero_2026, McDonnell_2020} and triply charged~\cite{Frese_2026} acetonitrile ions. 
Although CEI is very successful in observing weak processes, such as single and double hydrogen migration~\cite{McDonnell_2020}, the CEI methodology has limitations in unambiguously distinguishing Coulomb explosion events from particular isomerization processes and large amplitude atomic motions~\cite{Li_2017}. 
These challenges are exemplified in recent measurements of ionized 
acetonitrile~\cite{Diaz_tendero_2026, Frese_2026}.
This calls for 
direct spectroscopy techniques, capable of accessing and distinguishing signatures from distinct transient, isomeric structures.

\begin{figure*}[!htb]
\includegraphics[width=1\linewidth]{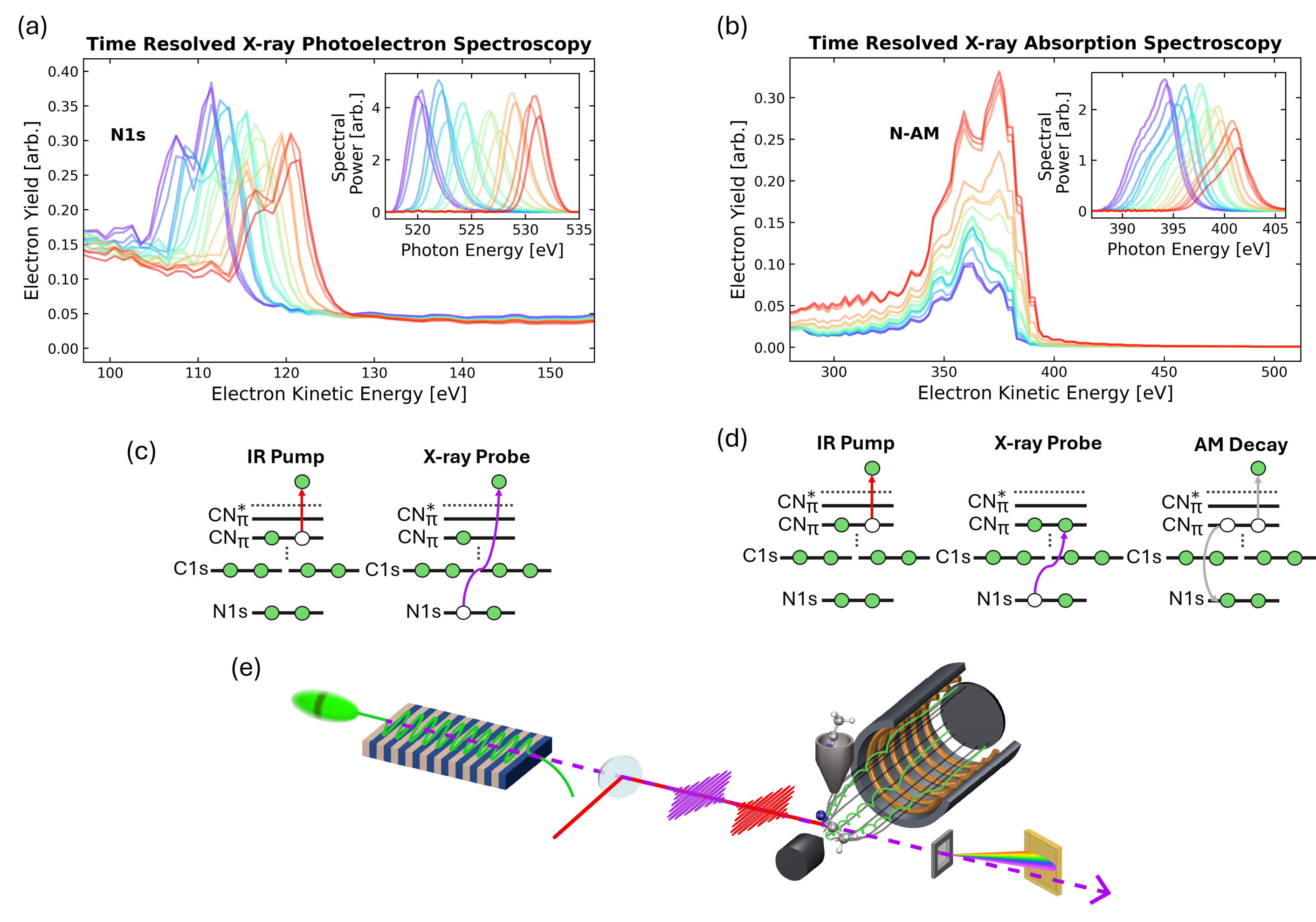}
\caption{\label{fig:XAS and bottle} Experimental method for trXAS and trXPS. (a) Electron kinetic energy spectra taken with a photon energy scan from 520 to 530~eV; the inset plot shows the x-ray spectra sorted on the center of mass of the photon energy distribution of each shot. The color coding, which corresponds to different photon energies, is consistent between plots to show the scans' distribution shift for the electron spectra. The nitrogen $1s$ electrons shift in kinetic energy with the change in photon energy because of direct photoionization. This kinetic energy is transformed into binding energy for trXPS. (b) The kinetic energy spectrum taken at 390 to 400~eV of the nitrogen Auger-Meitner electrons, which starts to grow in yield as the photon energy approaches the nitrogen $K$-edge. The electrons in this region are counted for trXAS. (c) Electron configuration for nitrogen $1s$ trXPS: acetonitrile is ionized with the strong-field IR pulse; then, for observation, the inner-shell $1s$ electron is ionized with the x-ray probe pulse. (e) Electron configuration for the nitrogen trXAS. First, a valence electron is ionized by a strong-field IR photon pulse, then an x-ray photon pulse excites the nitrogen $1s$ electron to a higher electronic level. Auger-Meitner decay fills the hole left by excitation, releasing the electron that is counted for our analysis. Each Auger-Meitner electron is used as an equivalent of a photon absorption. (d) Experimental schematic of the x-ray Free Electron laser and magnetic bottle spectrometer, with the IR pump (red) and x-ray probe (purple) pulses. The spectra of the x-ray pulses are measured on a shot-to-shot basis with a Fresnel zone plate (FZP) spectrometer~\cite{Larsen_2023}}
\end{figure*}

Core-shell electron binding energies and core-to-valence absorption spectra provide sensitive measurements of electronic density with atomic-site specificity. These observables can probe transient isomer structures using ultrafast x-ray sources, such as x-ray free-electron lasers~(FELs).
Ultrafast x-ray probes from FELs are 
well known to be sensitive to bond rearrangement in molecular photo-reactions ~\cite{McFarland_2014, Ingle_2022}. 
With the technique of time-resolved x-ray absorption spectroscopy (trXAS) the core-to-valence absorption spectra has been used to study a variety of molecular processes including dissociation~\cite{Pertot_2017, Schnorr_2019, IM_2026, Grassl_2026}, ring-opening isomerization~\cite{Bhattacherjee_2018, Attar_2017}, and internal conversion \cite{Wolf_2017}. Similarly, with time-resolved x-ray photoelectron spectroscopy (trXPS) the core-shell binding energy observable has been used to study photoinduced dissociation~\cite{Gabalski_2023, Rivas_2026}, and nonadiabatic dynamics~\cite{Mayer_2022, Gabalski_2023}.


qIn this work, we leverage the capabilities of x-ray FELs to perform trXAS and trXPS ~(see Fig.~\ref{fig:XAS and bottle}) to monitor the ultrafast emergence and evolution of transient isomeric structures. We used trXPS and trXAS, which are complementary techniques, to track the evolving electronic structure of singly charged acetonitrile  and provide access to spectral features that can be linked to the underlying structural reorganization of the molecule.


The comparison of the experimental trXAS and trXPS results with quantum chemical predictions enabled the identification of competing intermediate isomerization pathways.
Surprisingly, in spite of the significant structural rearrangement, we find that the binding energy measurements from trXPS do not change appreciably. Theoretical calculations show that the different structures emerging during the isomerization dynamics have only a limited effect on the electronic environment of the core electrons, resulting in only minor shifts in the associated binding energies. 
In contrast to the trXPS measurement, we find that the respective spectral signals from these isomers are separated more distinctly with trXAS. 
This is because the added excitation step to the valence orbital renders trXAS more sensitive to the outer-shell electron configuration that changes during isomerization in acetonitrile, and thus a more sensitive probe of the structural reorganization undergone by the molecule. 
Specifically, the experimental trXAS signal provides direct access to the ultrafast reorganization of the molecule from the initial acetonitrile structure to a linear L1$^{+}$ structure involving single hydrogen migration. 
Comparison with theoretical predictions also allows one to highlight additional features associated with further molecular rearrangements, towards cyclic and other linear structures involving double hydrogen migration. Our results thus reveal a subtle and detailed understanding of trXPS and trXAS respective experimental capabilities for certain molecular dynamic experiments, like acetonitrile, with trXAS providing substantially greater structural sensitivity for distinguishing transient isomers. 
Furthermore, our joint experimental and theoretical efforts enable the uncovering and tracking of transient isomerization structures, thus establishing time-resolved x-ray spectroscopy as a powerful, general strategy for the characterization of complex ultrafast molecular rearrangements.

\section{Methods}
\subsection{Experimental Method and Analysis}

This experiment was performed using the Time-Resolved Atomic, Molecular, and Optical Sciences~(TMO) Hutch~\cite{Walter_2022} at LCLS. 
The acetonitrile sample is strong-field ionized by an 800~nm laser pulse focused to produce $\sim10^{14}$~W/cm$^2$, and then probed with a femtosecond x-ray pulse. 
The x-ray pulses were generated using the superconducting accelerator operated at a repetition rate of $\sim 8.2$~kHz, to produce tunable x-ray pulses with a pulse duration of approximately 20~fs.
Photo- and Auger-Meitner electrons were collected with a magnetic bottle spectrometer~\cite{Borne_2024}, as shown in Fig.~\ref{fig:XAS and bottle}~(e).
The representative emission spectra are shown in Figs.~\ref{fig:XAS and bottle}~(a) and~(b).
Downstream of the interaction point, the x-ray spectrum was measured with a single-shot x-ray spectrometer~\cite{Larsen_2023}.

For trXAS measurements, the central energy of the x-ray pulse was tuned between 390 and 405~eV.
For trXPS, the photon energy was tuned between 520 and 530~eV.
The delay between the IR pump and x-ray probe was scanned in 100~fs steps, and the natural jitter between the laser and x-ray was recorded with an arrival time monitor (ATM)~\cite{Schorb_2012} which was used to rebin the spectra with higher resolution, as described in Sec.~\crossdocref{SI-Sec:ATM} in the Supplementary Information (SI). 


For nitrogen $1s$ trXPS, the electron configurations associated with core ionization steps are displayed in Fig.~\ref{fig:XAS and bottle}~(c), where neutral acetonitrile is ionized by the IR pulse, and the cation dynamics are measured by the x-ray probe pulse via the ionized nitrogen $1s$-level electron. This process is the same as the carbon $1s$ trXPS, whose data set is presented in Appendix~\ref{App:C1s}. The kinetic energy of the emitted photoelectron and corresponding x-ray photon energy are measured and correlated to produce the binding energy spectra. The trXPS spectra therefore probe time-dependent changes in the $1s$-level electronic environment.

For the trXAS measurement, the IR pump ionizes a valence electron, and x-ray pulses are scanned around the nitrogen pre-$K$-edge to excite a nitrogen $1s$ electron to a valence level, thus creating an inner-shell excitation that undergoes Auger-Meitner decay, shown in Fig.~\ref{fig:XAS and bottle}~(d). Since the Auger-Meitner electron yield is proportional to the probability of core excitation, it provides an indirect measure of x-ray absorption. The nitrogen trXAS is therefore reconstructed from the measured Auger-Meitner electron yield in the kinetic energy range of 300 - 400~eV as a function of x-ray photon energy.

SASE FEL pulses are stochastic in nature, due to random fluctuations in the electron bunches used to generate x-ray pulses.  This limits the resolution achievable through conventional spectroscopy techniques.  To overcome this limitation, a spectral-domain ghost imaging (SDGI) technique is used to take advantage of these spectral fluctuations to improve spectral resolution for both trXPS and trXAS~\cite{Li_2021_2, Li_2021, Driver_2020, Wang_2023, Borne_2024, Driver_2026}. With this technique, we find a spectral resolution of 1.58~eV, which is a 48\% improvement compared with traditional spectral centroiding. This analysis technique is described in detail in Appendix~\ref{App:ghost}.

\subsection{Theoretical Methods}
To interpret the experimental trXPS and trXAS signals in terms of acetonitrile's photoinduced isomerization, we first performed geometry optimization for the representative geometries shown in Fig.~\ref{fig:PES}, previously identified in Ref~\cite{McDonnell_2020}. A two-step procedure was followed: initial optimizations were first carried out using density functional theory (DFT) B3LYP hydrid functional~\cite{Becke1993,Lee1988,Stephens1994} with the 6-31++G(d,p) basis set~\cite{Petersson1988,Petersson1991,Clark1983}, followed by second-order Møller–Plesset perturbation theory (MP2)~\cite{Saebo1989,Frisch1990} with the aug-cc-pVTZ basis set~\cite{Dunning1989,Woon1993}. The ionization energies and the corresponding geometries obtained after the optimization are shown in Fig.~\ref{fig:PES}. All optimized structures were subjected to harmonic vibrational frequency analysis. The representative isomeric structures (labeled in Fig.~\ref{fig:PES}) were confirmed as to be local minima by ensuring that all vibrational frequencies are real. The transition geometries (displayed as unlabeled structures in Fig.~\ref{fig:PES}) were instead those associated with one imaginary vibrational frequency, corresponding to the motion of the reaction coordinate. All the optimization calculations were performed as implemented in \textit{Gaussian 16}~\cite{g16}.

Ab initio molecular dynamics (AIMD)~\cite{Iyengar2001,Schlegel2001} simulations were performed to capture the structural changes taking place during the isomerization process and identify the time window in which the isomeric structures in Fig.~\ref{fig:PES} appear in the experiment. The Atom-Centered Density Matrix Propagation (ADMP) method implemented in \textit{Gaussian 16} was used to carry out the trajectory-based simulations. All molecular dynamics (MD) simulations employed the B3LYP functional along with the 6-31++G(d,p) basis set. ADMP allows the nuclei to move classically in the cationic ground-state potential energy surface (PES) computed with density functional theory (DFT). To ensure adiabaticity in the trajectories, we set a time step of $\Delta t = 0.1$~fs and a fictitious electron mass of $\mu = 0.1$ amu. To ensure a statistically
meaningful sampling, 500 independent trajectories were propagated up to $t_{\mathrm{max}} = 1$~ps. We mimic the interaction of the IR pump by initiating the MD of the cation at $t_0 = 0$~fs using the geometry of the neutral ACN, i.e., sudden ionization and excitation in the Franck-Condon region. Simulations were conducted for different values of the nuclear kinetic energy, which represents the vibrational energy deposited on the molecule during the ionization event. This internal energy originates from the excess electronic energy imparted by the IR pump pulse and is assumed to be redistributed into nuclear motion on timescales short compared to the isomerization dynamics probed in the experiment. In the following, results will be shown for two values of internal energy, 7.5 and 10.0~eV, in order to sample different energy regimes and investigate energy-dependent dynamics. All trajectories were subsequently analyzed in order to assign the structures emerging during the MD simulations to the representative linear and triangle structures highlighted in Fig.~\ref{fig:PES}, following the protocol presented in Sec.~\crossdocref{SI-Sec:MD simulations} of the SI. Averaging over the obtained trajectories then allowed us to identify the time of appearance of the different linear and triangle structures involved in acetonitrile's isomerization.

\begin{figure*}[!htb]
\includegraphics[width=.95\linewidth]{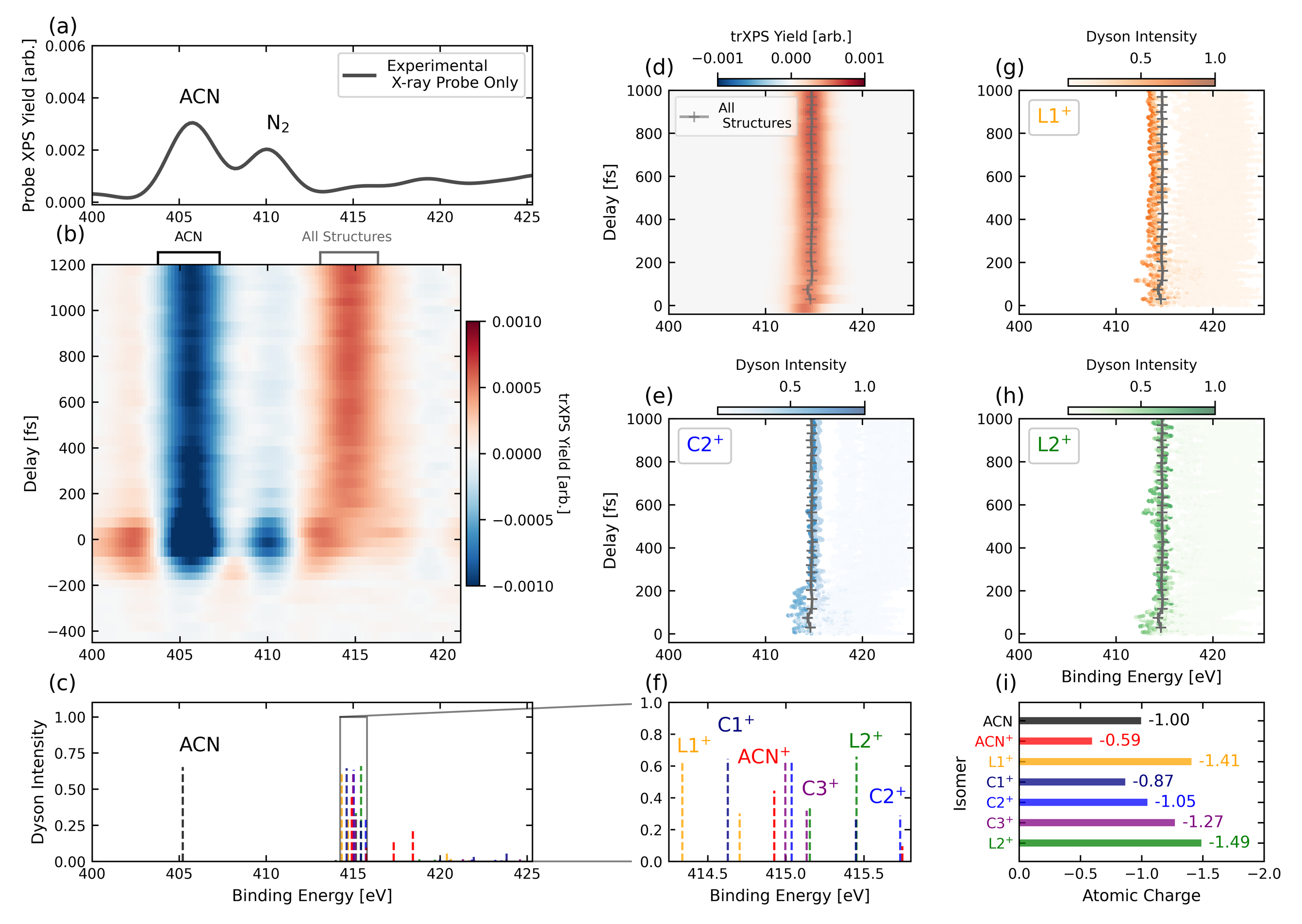}
\caption{\label{fig:XPS_N1s} The experimental trXPS for nitrogen $1s$ compared to theory. (a) 1-dimensional unpumped binding energy spectrum for nitrogen $1s$; the two spectral features are from neutral acetonitrile and diatomic nitrogen. (b) Nitrogen $1s$ trXPS; a 2-dimensional map of the experimental data binding energy spectra as a function of pump-probe delay. Each delay window has the unpumped spectra subtracted, causing the negative blue color of the photoelectrons from the neutral features. The red feature is from the photoelectrons of the cation acetonitrile, including the isomerization structures. (c) Theoretical binding energies of the photoelectrons from the neutral and cation acetonitrile, including the different isomerization structures, which are tightly grouped around 415~eV. (f) Focused window on the cation area of the binding energy spectrum around 415~eV, where the isomerization structures are expected. (d) 2-dimensional map of Gaussian fit at positive delays for the trXPS spectra; the fit procedure is described in Sec.~\crossdocref{SI-Sec:Gauss} of the SI. The gray line is the expected value of the Gaussian for each delay. (g), (e), (h) Theoretical trXPS for trajectories selected by the final state (L1$^{+}$, C2$^{+}$, and L2$^{+}$). While the given trajectories go through different isomer structures before stabilizing, they predominantly occupy their respective final states. The trajectories for each structure are presented in the Supplemental Material Video. The calculated binding energy of each structure in different trajectories is plotted as dots, with color mapping the Dyson intensity. These can be compared to the gray line of the expected value of the Gaussian. (i) Theoretical values of the nitrogen atomic charge for different isomers.}
\end{figure*}

To have a direct comparison of the temporal features observed in the experimental trXPS and trXAS signals with the information provided by the MD simulations, electronic-structure calculations were performed using the \textit{OpenMolcas} software~\cite{molcas.1,molcas,LiManni2023} to determine the core-level electronic properties of the relevant isomers. The workflow is detailed in Sec.~\crossdocref{SI-Sec:Calculations} of the SI. The optimized geometries obtained from MP2 level of theory were used as starting points for the calculations. The cc-pVTZ basis set was consistently employed for all calculations modeling the neutral, the IR-pump-ionized, and x-ray-probe-excited or -ionized species. First, for the (neutral or singly ionized) representative structures shown in Fig.~\ref{fig:PES}, electronic-structure calculations were performed at the Complete Active Space Self-Consistent Field (CASSCF) level of theory with the state-average (SA) formalism~\cite{Roos1992,RASSCF,Roos1980CASSCF}, accompanied by second-order perturbation theory using the extended multi-state complete active space Second-Order Perturbation Theory (XMS-CASPT2) approach to account for dynamic electron correlation effects~\cite{CASPT2,CASPT2.1,XMS}. Second, for the same representative structures, distinct core-excited and ionized states were calculated with the Restricted Active Space Self-Consistent Field (RASSCF) method with the SA formalism, also in this case followed by second-order perturbation theory corrections with the XMS-RASPT2 approach. The methodology allows one to model core-excitation and ionization by x-ray probe pulses tuned to different element-specific $K$-edges, by restricting single occupation of the nitrogen or carbon $1s$ orbitals of the molecule~\cite{LiManni2023}. For all structures, we accounted for orbital relaxation following core-excitation or ionization, thereby assessing the suitability of the chosen active space for the description of all ground, valence- and core-excited states of the molecule. Finally, electronic-structure properties were computed for a comparison with the experimental signals. To interpret the spectral features of the trXPS signals, we computed the binding energies between the states of the initial and core-ionized species, quantifying the strength of the associated photoelectron signal via the norm of the corresponding Dyson orbital. To model trXAS, we instead computed the core-to-valence transition energies, quantifying the strength of the associated absorption signal via the corresponding oscillator strength.  In addition to performing calculations of trXPS and trXAS for the structures identified in Fig.~\ref{fig:PES}, the same protocol was also employed for all the geometries emerging during a few representative trajectories (see Fig.~\ref{fig:XPS_N1s} and Fig.~\ref{fig:XAS fig}). More details are provided in the SI.

\section{Discussion}

\subsection{trXPS: Cation Dynamics}

We collected the time-resolved x-ray photoelectorn spectrum at both $400$~eV and $525$~eV to measure the binding energy of the carbon and nitrogen $K$-shell electrons.
The trXPS signal for both carbon and nitrogen $K$-edge of the tracks the acetonitrile cation dynamics.
We focus on the binding energy region where spectral features from the minimum energy structures are theoretically predicted to appear.
The kinetic energy spectrum recorded with the electron spectrometer, is initially sorted according to the pump-probe delay, corrected for jitter by the single-shot arrival time monitor. 
For each delay bin, the corresponding x-ray photon energy and kinetic energy spectra are analyzed using the correlation-based spectral domain ghost imaging technique~(SDGI) described in Appendix~\ref{App:ghost}. 
Fig.~\ref{fig:XPS_N1s}~(a) shows the result of this procedure for the ground-state molecule, recorded in the absence of the ionizing laser pulse.
The spectrum shows two features, one at $405$~eV and a second at $410$~eV.
The latter corresponds to the nitrogen $K$-shell ionization of residual N$_2$ in the vacuum chamber, where as the former is from neutral acetonitrile molecules. 
The N$_2$ signal used to calibrate the electron binding energy axis. 

The trXPS for the nitrogen $K$-shell is shown in Fig.~\ref{fig:XPS_N1s}~(b), as a two-dimensional map showing the electron binding energy as a function of pump-probe delay.
We subtract the ground-state spectrum shown in Fig.~\ref{fig:XPS_N1s}~(a) to highlight the transients in the spectrum.
For positive delays, we observe negative features in the differential map, corresponding to a bleaching of the ground state of both acetonitrile and N$_2$.
Simultaneously, the positive feature at 415~eV results from the formation of acetonitrile cation. 
In the region where the IR-pump and x-ray probe pulses overlap, we observe a broad transient feature from photoelectron sidebands produced by the simultaneous absorption of the IR and x-ray photons.
This feature is used to estimate the time-resolution of the measurement, by integrating the yield of sideband electrons in a background  region, we extract a temporal resolution of approximately 160~fs; this process is described in Sec.~\crossdocref{SI-Sec:Sidebands}~and~\crossdocref{SI-Sec:ATM} of the SI.

Theoretical calculations of the representative isomeric geometries and neutral acetonitrile are directly compared to the experimental trXPS and are presented in Fig.~\ref{fig:XPS_N1s}~(c). 
The position of these lines represents the calculated binding energy; the height of each line is the corresponding Dyson intensity. 
The neutral acetonitrile peak is predicted at 405~eV, in very good agreement with previous experimental and theoretical results~\cite{deBrito1993, Bureau1997}. 
This spectral feature is well separated from the peaks due to the cationic states, including the isomers, which are clustered around 415~eV. 
Additionally, an expanded plot of the calculated binding energies (is shown in Fig.~\ref{fig:XPS_N1s}~(f)), shows that the different isomers are separated by less than the experimental spectral resolution of 1.58~eV. 
Consequently, although trXPS clearly distinguishes neutral ACN from ACN$^{+}$, the individual isomeric structures cannot be spectrally resolved from their binding energies alone.

\begin{figure*}[!htb]
\includegraphics[width=.95\linewidth]{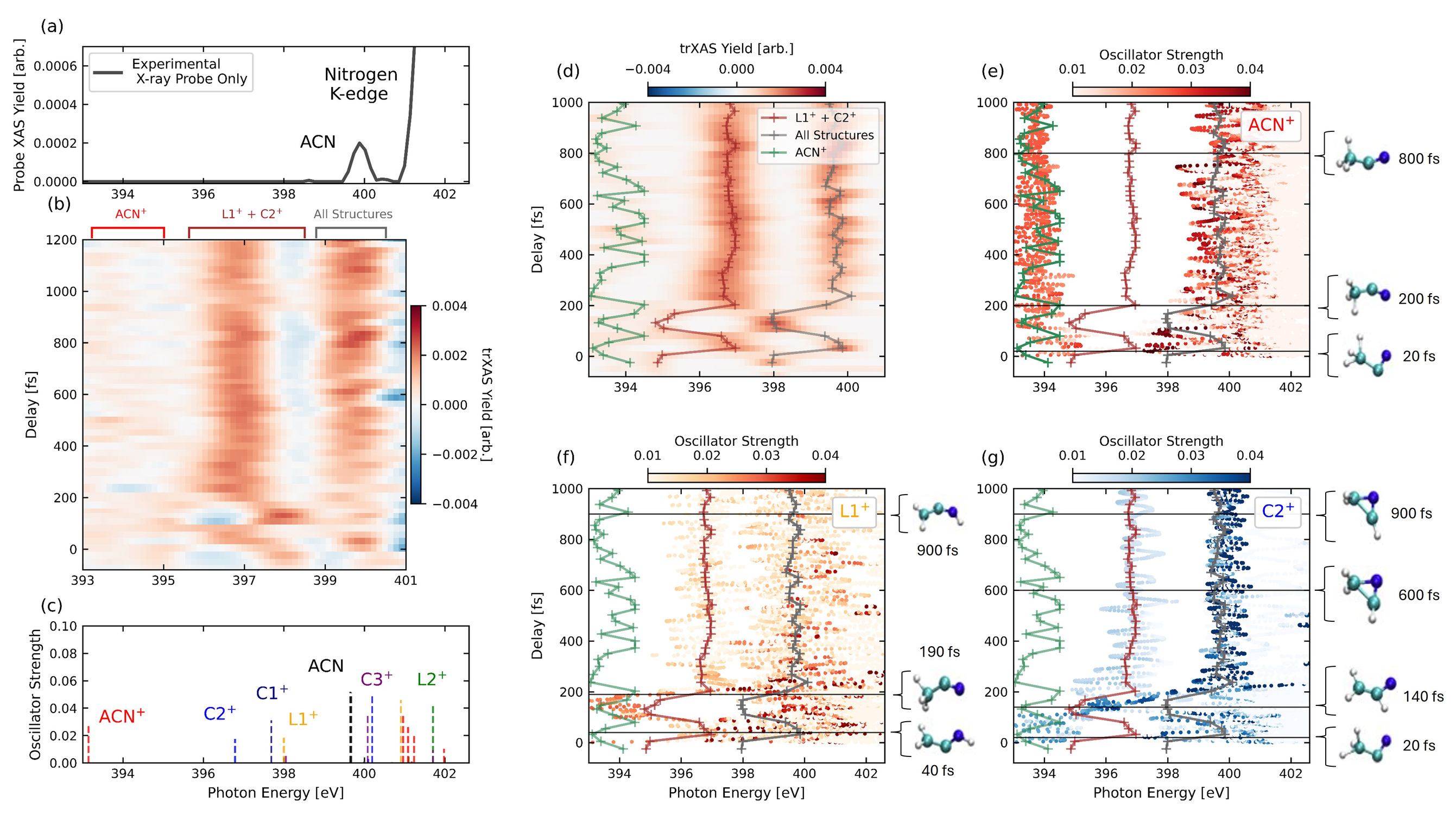}
\caption{\label{fig:XAS fig} Nitrogen trXAS with comparison to theoretical calculations. (a) 1-dimensional unpumped nitrogen absorption spectrum; the spectrum only shows neutral absorption at 400~eV. Additionally, there is a pre-edge feature at 401~eV as the photon energy approaches the nitrogen $K$-edge. (b) The trXAS 2-dimensional spectra are plotted for each delay window with the unpumped spectra subtracted. There are three main regions of absorption, which can be separated based on theoretical calculations: ACN$^{+}$ at 394~eV, L1$^{+}$ + C2$^{+}$ at 396~eV, and all structures at 400~eV. (c) Theoretical absorption values for the equilibrium geometries of the isomerization structures; the height of each line is the relative oscillator strength. (d) Gaussian fits of the experimental trXAS spectra are shown for each delay bin; the fitting procedure is described in Sec.~\crossdocref{SI-Sec:Gauss} of the SI. Green, brown, and gray represent the two Gaussian expected values for the three regions of absorption, ACN$^{+}$, L1$^{+}$ + C2$^{+}$ and all structures, respectively. (e), (f), (g) Theoretical time-resolved absorption spectra for trajectories that demonstrate each respective isomer structure, compared to the experimental Gaussian expected values. Snapshots of a few structures from the selected trajectories were taken at specific times, highlighting some of the very short-lived intermediate structures through which the acetonitrile cation passes during the isomerization process.}
\end{figure*}

To examine the time-dependent spectral signatures of the various isomers, theoretical trXPS signals were calculated for a few representative trajectories, which converge to L1$^{+}$, C2$^{+}$, and L2$^{+}$ at long time delays.
These spectra are shown in Fig.~\ref{fig:XPS_N1s}~(g), (e), (h), respectively.  
The calculated binding energies are represented by individual points, with the color indicating the corresponding Dyson intensity, and are compared to the expected value from a time-resolved Gaussian fit to the experimental cation feature. The 2-dimensional map of the fit is shown in Fig.~\ref{fig:XPS_N1s}~(d), and the fitting procedure is described in Sec.~\crossdocref{SI-Sec:Gauss} of the SI. 
The proximity of the binding energy values for the different isomers holds for the time-resolved calculations. 
The experimental cation feature follows the energy range predicted by theory but without sufficient spectral resolution, the L1$^{+}$, C2$^{+}$, or L2$^{+}$ structures are not uniquely distinguishable.

The small separation of $K$-shell binding energies for the isomeric structures is a result of the relatively weak sensitivity of the nitrogen $1s$ binding energy to the structural rearrangements of the molecule. 
Although isomerization does affect the local electronic environment of the nitrogen site, the resulting core-level binding energy shifts remain below the experimental spectral resolution. 
To understand the origin of these small spectral shifts in the trXPS signal, we analyzed the atomic charge around the nitrogen atom for neutral acetonitrile and the relevant isomer structures, as displayed in Fig.~\ref{fig:XPS_N1s}~(i). 
The charge is only moderately affected by the different structures, but not sufficiently to induce significant changes in the nitrogen $1s$ binding energy. 
Consequently, trXPS provides a clear probe of the formation and evolution of the acetonitrile cation, but under the experimental conditions, the isomerization pathways can not be uniquely identified. 

We have focused on the interpretation of the nitrogen $K$-shell trXPS signal, and a similar analysis of the carbon $K$-shell is presented in Appendix~\ref{App:C1s}, Fig.~\ref{fig:XPS Carbon 1s}. 
The carbon measurements exhibit similar cation dynamics but have worse spectral resolution due to overlapping contributions from the two carbon atoms in acetonitrile. 

\begin{figure*}[!htb]
\includegraphics[width=.88\textwidth]{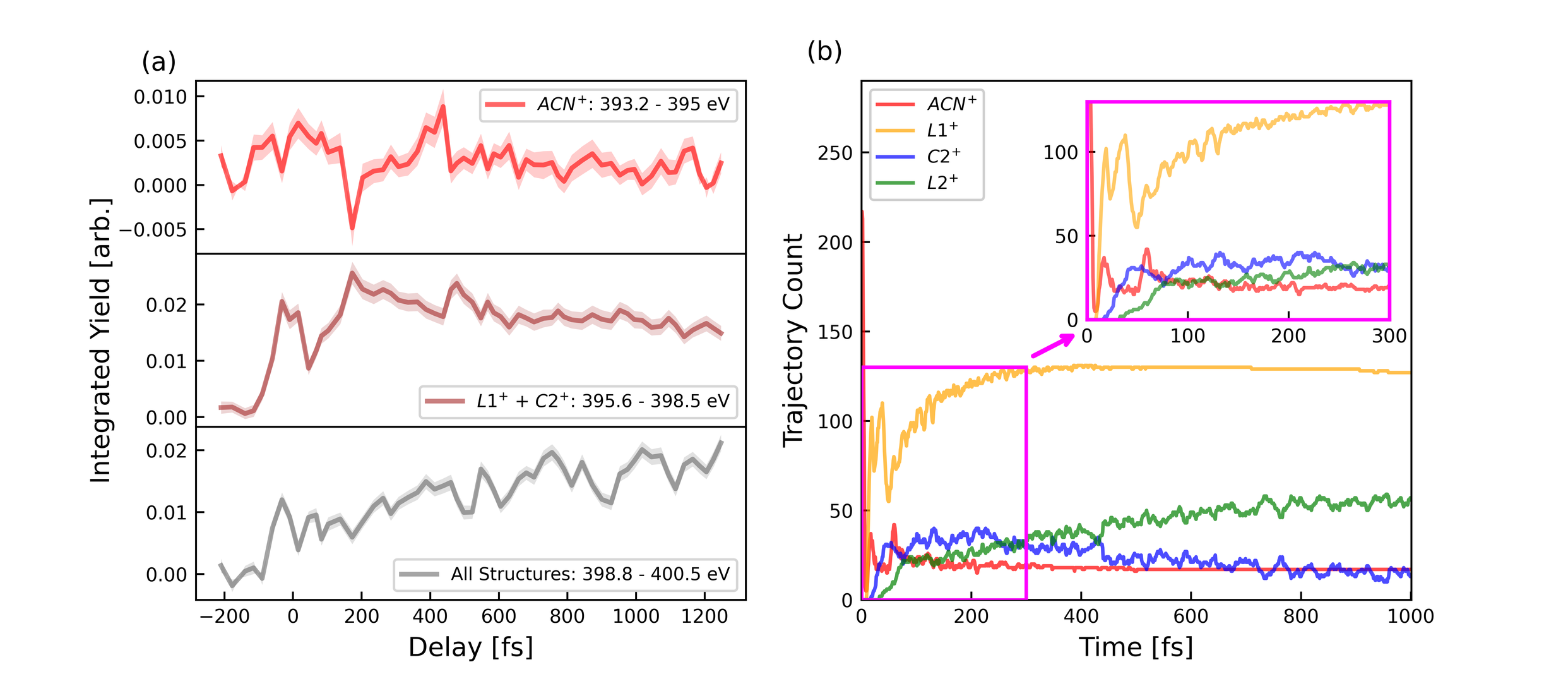}
\caption{\label{fig:XAS lineouts} Time-resolved experimental yield compared to theoretical trajectory count. (a) Integrated yield of the experimental trXAS spectra at the energy windows designated in Fig.~\ref{fig:XAS fig}~(b), for the ACN$^{+}$, L1$^{+}$ $+$ C2$^{+}$, and all structures area. Error bars are calculated from a jackknife method described in Sec.~\crossdocref{SI-Sec:error} of the SI. (b) Time-dependent calculated trajectory count for each structure of interest, with an inset focused on the first 300~fs in time.}
\end{figure*}

\subsection{trXAS: Separation of Isomer Structures}

In spite of the significant structural reorganization in the isomerization of the acetonitrile cation, both experimental and theoretical trXPS results show a surprisingly moderate shift in binding energy for the different isomers. 
To gain additional, complementary information on the dynamics, we employed trXAS, which monitors the core-to-valence transition energies as a function of pump-probe delay. 
In contrast to trXPS, the nitrogen $K$-edge trXAS signal (Fig.~\ref{fig:XAS fig}) is expected to show separated absorption features associated with different acetonitrile isomers. 
Theoretical calculations of core-to-valence excitation energies allow assignment of spectral regions to isomer structures. 
Specifically, the region associated with the L1$^{+}$ single-hydrogen-migration and C2$^{+}$ triangle structure is separated by $\sim5$~eV from the lower-energy ACN$^{+}$ cation feature and from the higher-energy region containing contributions from multiple structures. 
This energy separation is easily resolved in our measurement. 

For nitrogen trXAS, the photon energy was scanned in the region below the nitrogen $K$-edge.
Auger-Meitner electrons were counted in the kinetic energy range of $300 - 450$~eV. 
The experimental absorption spectrum of the x-ray probe is shown in Fig.~\ref{fig:XAS fig}~(a). 
The ground state spectrum, recorded in the absence of the ionization laser pulse, shows a resonance near $400$~eV.
Above this resonance, there is a strong increase in absorption as the photon energy moved above the $K$-edge.
The predicted core-to-valence excitation energies and oscillator strengths for the equilibrium geometries are shown in Fig.~\ref{fig:XAS fig}~(c). 
The absorption of ACN$^{+}$ is close to $393$~eV, while the triangle structures: C1$^{+}$, C2$^{+}$, and C3$^{+}$, and the single hydrogen migration structure of L1$^{+}$ are at a higher energy, $\sim398$~eV. 

The experimental trXAS two-dimensional map is shown in Fig.~\ref{fig:XAS fig}~(b); the absorption spectrum is shown for each pump-probe delay.
Again we present this data as a differential map, where the ground-state, x-ray-only, spectrum has been subtracted. 
We observe, strong positive absorption features, corresponding to cationic structures produced by the IR pump. 
Three distinct regions of absorption emerge past 200~fs; the spectral regions can be assigned with the aid of theoretical trXAS, shown in Fig.~\ref{fig:XAS fig}~(e), (f), and (g). 
These calculations follow representative trajectories converging to the ACN$^{+}$, L1$^{+}$, and C2$^{+}$ structures at long time delays, respectively; in the spectra scatter plots, the points position is the excitation energy, and the color scale represents the oscillator strength. Selected molecular geometries along each trajectory are also shown for comparison. 
The lowest-energy experimental region near 394~eV is associated with ACN$^{+}$, while the feature near 396~eV is associated with trajectories that form the L1$^{+}$ single-hydrogen-migration and C2$^{+}$ triangle configurations. The highest-energy region near 400~eV has contributions from all predicted theoretical structures and neutral ACN.

To resolve temporal shifts in the absorption features, the experimental trXAS was modeled with three Gaussian functions at each pump-probe delay, as shown in Fig.~\ref{fig:XAS fig}~(d). 
The procedure for this fit is described in Sec.~\crossdocref{SI-Sec:Gauss} of the SI. 
The expected values of the three Gaussians are plotted in green, brown, and gray for the three absorption regions of ACN$^{+}$, L1$^{+}$ and C2$^{+}$ structures, and in the higher-energy region for all structures, respectively. 
The lowest-energy region near 394~eV of the ACN$^{+}$ is substantially weaker, and the expected value for this region therefore fluctuates more; however, the fluctuations are within the absorption region when compared to theory in Fig.~\ref{fig:XAS fig}~(e). This Gaussian-fitting technique picks up the pronounced shifts in absorption within the first 200~fs, due to rapid dynamics following initial ionization. The experimental shifts can be compared directly to the theoretical trXAS spectra plotted in Fig.~\ref{fig:XAS fig}~(e), (f), and (g). 

The experimental trXAS signal shows ultrafast spectral shifts, predominantly below 300~fs, also present in the theoretical trXAS trajectory calculations. These shifts reflect the instability of the molecular structure following pump ionization. To better highlight this point, for the representative trajectories shown in Figs.~\ref{fig:XAS fig}~(e), (f), and (g), we display snapshots of the transient molecular structures involved in acetonitrile isomerization alongside the associated, predicted trXAS spectral features. For instance, the representative ACN$^+$ trajectory shown in Fig.~\ref{fig:XAS fig}~(e) highlights a rapid bending within the first few tens of femtoseconds ($<$20~fs), with the molecule retaining the ACN$^{+}$ bond arrangement but with a CCN bond angle of almost 90 degrees. This bending leads to a shift of the trXAS signal towards the region between 394~eV and 396~eV. At longer time delays, the predicted spectral band centered at 394~eV reflects oscillations of the molecule around the equilibrium ACN$^{+}$ structure. In contrast, the representative L1$^{+}$ trajectory in Fig.~\ref{fig:XAS fig}~(f) highlights very rapid hydrogen migration taking place already within the first 40~fs, with the molecule then alternating between the L1$^{+}$ and ACN$^{+}$ structures within the first 200~fs, and finally converging to the L1$^{+}$ structure and oscillating around this equilibrium geometry. The predicted trXAS signal highlights the spectral shifts associated with this rapid hydrogen migration. Similar shifts can be observed for the representative C2$^{+}$ trajectory, which undergoes significant bending and hydrogen migration within the first hundreds of femtoseconds to converge around the C2$^{+}$ equilibrium structure. The bending of the molecule and the formation of other short-lived structures within the first few hundred femtoseconds can thus account for the ultrafast spectral shifts observed in the experiment below 300~fs. The L1$^{+}$ and C2$^{+}$ structure contributions cannot be fully experimentally separated in the absorption region near 396~eV, due to the close core-to-valence excitation energies. The higher-energy region near 400~eV has contributions from all trajectories, including the trajectory that goes through the L2$^{+}$ structure, which is presented in Fig.~\crossdocref{SI-fig:trXAS L2} in Sec.~\crossdocref{SI-Sec:isonitrile} of the SI.

The temporal dynamics of the three absorption regions are quantified by their integrated yield shown in Fig.~\ref{fig:XAS lineouts}~(a), and compared to the theoretical structural evolution from molecular dynamics simulations in Fig.~\ref{fig:XAS lineouts}~(b). The low-energy ACN$^{+}$ region has a relatively lower yield, with variations within the first 200~fs. The region with contributions due to L1$^{+}$ and C2$^{+}$ displays quick fluctuations in yield at early times, followed by a small decrease at long delays; in contrast, the high-energy region with contributions from all structures has a slight increase at long time delays. The experimental trends are consistent with the molecular dynamics simulations displayed in Fig.~\ref{fig:XAS lineouts}~(b) for an internal energy of 10~eV (theory results at 7.5~eV are detailed in the SI). Figure~\ref{fig:XAS lineouts}~(b) shows a sharp decrease in the population of the ACN$^{+}$ structure, accompanied by a concomitant rise in the population of the L1$^{+}$ structure within the first hundreds of femtoseconds. Significant amounts of the triangle and linear L2$^{+}$ structures emerge within this early time frame, although the formation of triangle structures is predicted to decrease at longer times. The experimental yield ratio of $\sim 4$ between L1$^{+}$ to ACN$^{+}$ at long time delays is well reproduced by our simulations for a value of the internal energy ranging between $7.5~\mathrm{eV}$ and $10~\mathrm{eV}$ (see Fig.~\ref{fig:XAS lineouts}~(b) and Fig.~\crossdocref{SI-fig:comparison_internal_energy} in the SI). The agreement between the experimental yields and theoretical trajectory count at long time delays provides further evidence that the absorption region contains contributions from both the L1$^{+}$ and C2$^{+}$ configurations. Furthermore, although the experimental results do not single out a spectral region due exclusively to the L2$^{+}$ structure, the agreement between experiment and theory for the other isomers (ACN$^{+}$ and L1$^{+}$) provides indirect support for double hydrogen migration and the emergence of L2$^{+}$.

For the results shown in Fig.~\ref{fig:XAS lineouts}~(b) for an internal energy of 10~eV, the L2$^{+}$ isonitrile structure shows an increase in theoretical counts at long time delays. This follows well with the theoretical isomerization pathway, where the molecule first undergoes single hydrogen migration, then bends to the triangle structure, finally straightening out to the isonitrile. The higher-energy absorption region shows an increase at long delays, which includes the theoretical absorption of the L2$^{+}$ structure. This increase in experimental yield could be attributed indirectly to the L2$^{+}$ structure, providing further experimental evidence of the complex theoretical isomerization process.

\section{Conclusions}

In summary, we present a closely coupled experimental and theoretical investigation of the ultrafast structural rearrangement of the acetonitrile cation. 
We show that ultrafast x-ray probe spectroscopy is a powerful tool for providing unambiguous experimental evidence for isomerization pathways. 
In particular, we show that nitrogen trXAS measurements in acetonitrile resolve an absorption region associated with the L1$^{+}$ single-hydrogen-migration and C2$^{+}$ triangle structures. 
Comparison with molecular dynamics simulations reveals the time dynamics of the observed bands: while the L1$^{+}$ structure quickly fluctuates after time zero, the C2$^{+}$ structure decreases at long time delays. 
The increase in the higher-energy absorption region yield at long time delays is consistent with the predicted formation of the L2$^{+}$ isonitrile structure, providing indirect evidence for the final stage of the isomerization pathway.

An unexpected finding from this work is the greater spectral sensitivity of trXAS to isomerization of the acetonitrile cation compared with trXPS, in spite of the significant structural rearrangement for the case of acetonitrile. 
Although the core-level binding-energy shifts associated with the different isomers remain within the experimental energy resolution of trXPS, their core-to-valence excitation energies are more clearly separated in for this system. 
The relative sensitivity of trXAS and trXPS depends on the specific molecular system and structural dynamics under investigation, and our results demonstrate that core-to-valence transitions can provide substantially greater contrast for closely related transient isomers. 
These results, here exemplified for acetonitrile, establish trXAS as a powerful element-specific probe of competing structural rearrangements in molecular cations, and provide a general framework for investigating complex ultrafast rearrangements in more complex molecular systems. 
Our results highlight the importance of close integration and synergy between theory and time-resolved FEL-based x-ray spectroscopy experiments to design and identify the most suitable spectroscopy techniques to reveal and track the emergence and evolution of ultrafast photoinduced transient structures. 
In summary, this study has demonstrated that the combination of trXAS and trXPS spectroscopies performed at x-ray FELs facilities, paired with dynamics simulations, seems to be an ideal tool for the investigation of complex molecular isomerization processes. We anticipate that the methodology used in this work, including the spectral domain ghost imaging data analysis that significantly improved the signal-to-noise ratio, will inspire many more investigations in other complex systems.

\begin{figure*}[t]
\includegraphics[width=.9\textwidth]{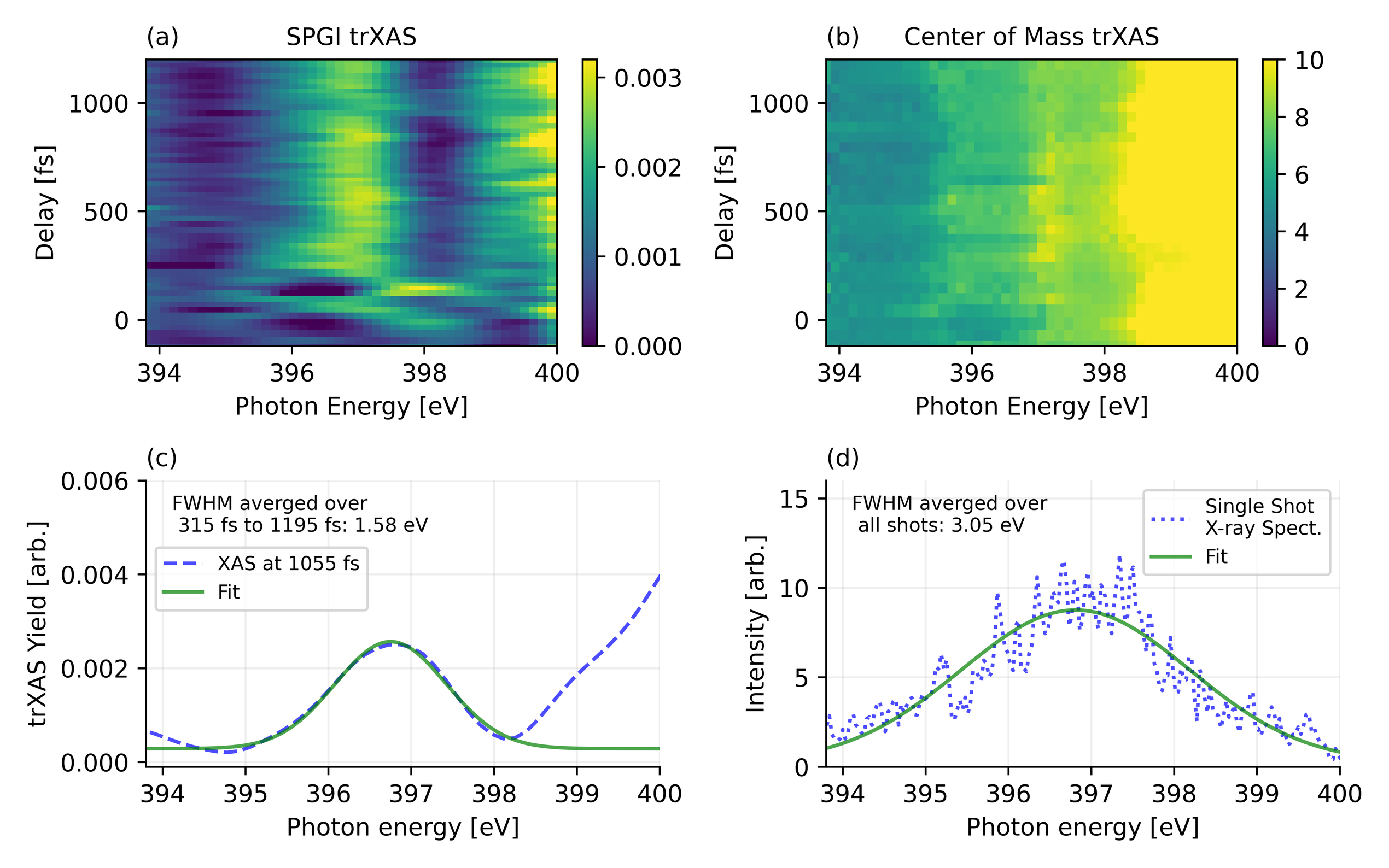}
\caption{ Spectral resolution improvement comparing SPGI and center-of-mass trXAS. (a) Reconstructed trXAS using the SPGI optimization techniques. (b) trXAS sorted by taking the center of mass of each x-ray spectrum. (c) Single delay point of the SPGI XAS spectrum fit to a Gaussian in green; this is done at all delay points between 315~fs and 1195~fs. The FWHM is calculated for each delay slice and averaged to calculate a 1.58~eV resolution. (d) Single-shot photon spectra and Gaussian fit: each shot has been fitted to a Gaussian, and the FWHM has been averaged to get an estimation of 3.05~eV resolution.  \label{fig:Spook_vs_COM}   }
\end{figure*}

\begin{acknowledgments}
This work was funded by the U.S. DOE, Office of Science, Office of Basic Energy Sciences~(BES), Chemical Sciences, Geosciences, and Biosciences Division~(CSGB) under contract No DE-SC0012376 (C.B., A.C.L.,S.B.,N.B.)
Use of the Linac Coherent Light Source~(LCLS), SLAC National Accelerator Laboratory, is supported by the U.S. DOE, Office of Science, Office of Basic Energy Sciences~(BES) under Contract No. DE-AC02-76SF00515.
We acknowledge financial support from the European Research Council (ERC) under the European Union's Horizon 2020 research and innovation programme (grant agreement no. 951224, TOMATTO), the Spanish Ministry of Science and Innovation under grants PID2022-138288NB-C31,  PID2022-138470NB-I00 and PID2025-174229NB-I00, the Ramón y Cajal program (RYC2023-044186-I) financed by MICIU/AEI/10.13039/501100011033 and the FSE+, the ``Severo Ochoa'' Programme for Centres of Excellence in R\&D (CEX2020-001039-S), the ``María de Maeztu'' Programme for Units of Excellence in R\&D (CEX2023-001316-M), and the regional government of Madrid (Spain) through the Tecnologías 2024 program, project MATRIX-CM (Grant No. TEC-2024/TEC-85), and the Proyecto Sinérgico ACXIOM (grant No. SYG-2024/TEC-815). We acknowledge the generous allocation of computer time at the Centro de Computación Científica at the Universidad Autónoma de Madrid (CCC-UAM), and the Red Española de Supercomputación through access to the Mare Nostrum supercomputer.
A.C.L. gratefully acknowledges the support of the National Science Foundation under Grant No. 2153503.
The work by E.T., T.D., E.I., J.W., and J.P.C. was supported by the U.S. DOE, Office of Science, Office of Basic Energy Sciences~(BES), Chemical Sciences, Geosciences, and Biosciences Division~(CSGB).
The work by K.B. was partially supported DOE, BES, CSGB, grant no. DE-FG02-86ER13491. 

The authors declare no competing interests.

\end{acknowledgments}

\section*{Data Availability}

Data are available from the authors upon reasonable request.

\begin{figure}[t]
    \centering
    \includegraphics[width=\linewidth]{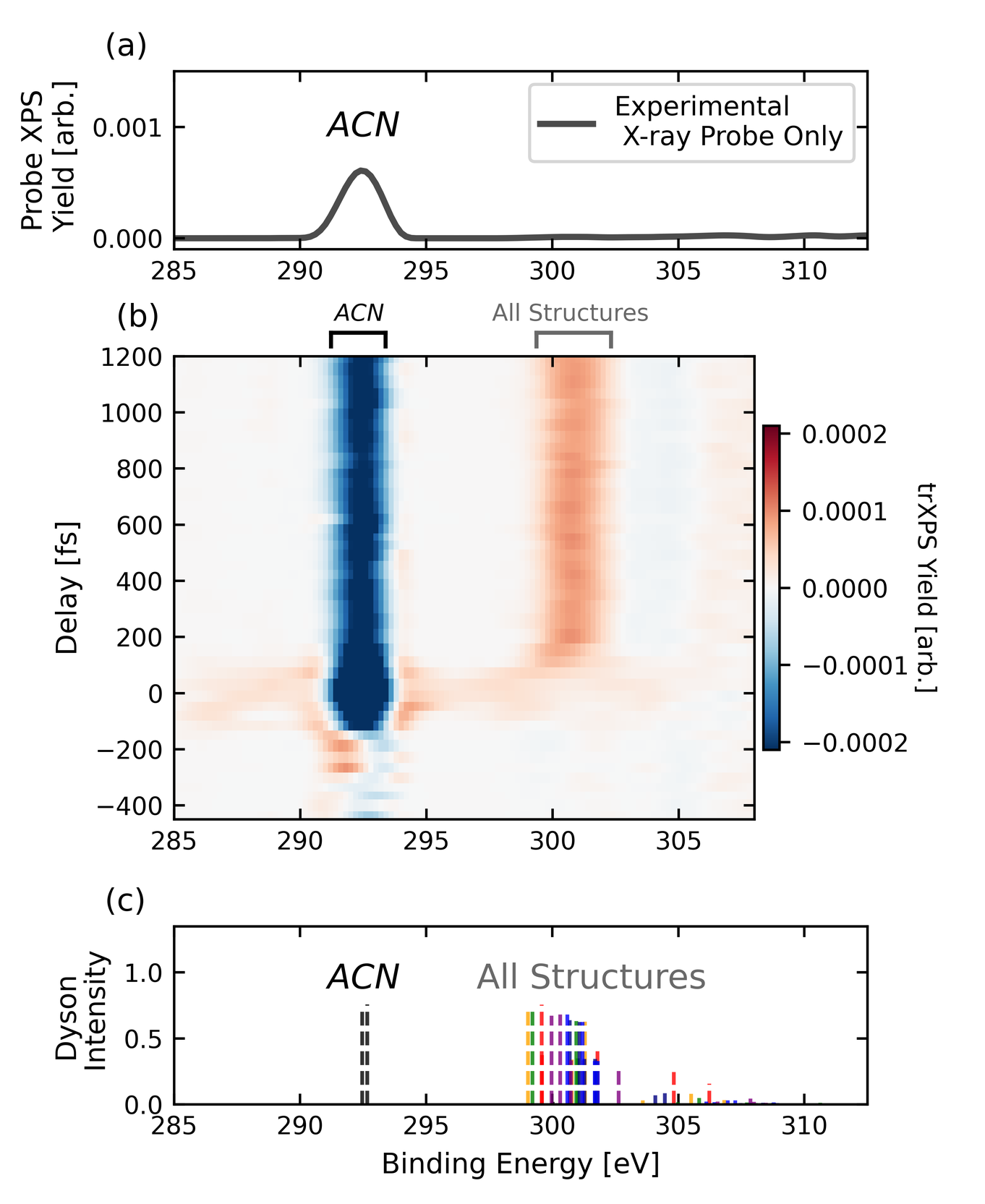}
\caption{\label{fig:XPS Carbon 1s} Carbon $1s$ expirmental trXPS compared to theory. (a) Experimental x-ray probe spectrum; the only feature is from the neutral acetonitrile. (b) 2-dimensional trXPS of the electron binding energy as a function of pump-probe delay, with the x-ray spectrum subtracted. The blue feature is electrons from the neutral acetonitrile and the red is from the cation acetonitrile. (c) Theoretical binding energies of the different isomer structures and neutral ACN, with the height of each line depicting the associated Dyson intensity.}
\end{figure}

\appendix

\color{black}

\section{Spectral Domain Ghost Imaging}
\label{App:ghost}
There is an inherent limitation in spectral resolution that comes from the spectral fluctuations of a SASE FEL pulse. We employ the SDGI technique, which correlates the x-ray photon spectral results with the electron signal to improve resolution. This technique has been shown to improve spectral resolution with electron spectroscopy techniques \cite{Wang_2023, Borne_2024}, both with XAS \cite{Li_2021, Driver_2020, Driver_2026} and XPS \cite{Li_2021_2}. For ghost imaging, a linear equation can be built as $\boldsymbol{A}\boldsymbol{x}=\boldsymbol{b}$, where $\boldsymbol{A}$ is a reference measurement, $\boldsymbol{b}$ is a bucket measurement, and $\boldsymbol{x}$ is the x-ray absorption spectrum, measured indirectly. To solve for $\boldsymbol{x}$, a least-squares solution is used where the Euclidean norm of the residual is minimized to estimate the best solution \cite{Wang_2023}, as shown in Eq.~(\ref{spook}). This technique is comparable to a linear regression, where regularization parameters are used to further reduce error in the solution. 

\begin{equation}{\Vert}\boldsymbol{A}\boldsymbol{x}-\boldsymbol{b}{{\Vert}}_{2}^{2} + {\lambda}_{1}{\Vert}\boldsymbol{x}{{\Vert}}_{1}+{\text{Ind}}_{+}(\boldsymbol{x})+{\lambda}_{2}{\Vert}\boldsymbol{L}\boldsymbol{x}{{\Vert}}_{2}^{2} \label{spook}\end{equation} 

In Eq.~(\ref{spook}), $\lambda_{1}$ is the hyperparameter for smoothness and penalizes the $\boldsymbol{x}$ solution with the Manhattan norm. The $\lambda_{2}$ hyperparameter for sparsity penalizes the Euclidean norm of the Laplacian of $\boldsymbol{x}$. The optimization of these hyperparameters is obtained with k-fold cross-validation \cite{Fushiki_2011}, which is explained further in the SI. The $\text{Ind}_{+}(\boldsymbol{x})$ is a term used to ensure a non-negative solution for $\boldsymbol{x}$; if $\boldsymbol{x}$ is negative, the term goes to infinity; otherwise, it is zero. 

For our experiment, the reference measurement is the x-ray spectrum from the Fresnel zone plate spectrometer \cite{Larsen_2023}, and the bucket measurement is the electron signal from the magnetic bottle spectrometer. Both the reference $\boldsymbol{A}$ and bucket $\boldsymbol{b}$ measurements are taken on a shot-by-shot basis; the bucket measurement for trXAS is the yield of nitrogen Auger-Meitner electrons, and for trXPS it is the photoelectron spectra of either the carbon or nitrogen $1s$ electrons. 

The improvement of spectral resolution for the trXAS signal is shown in Fig.~\ref{fig:Spook_vs_COM} by comparing the SPGI and center-of-mass trXAS. The calculated spectral resolution of SPGI is found by fitting the most isolated absorption feature in the trXAS to a Gaussian and then calculating the FWHM. In principle, the narrowness of these features is dependent on spectral resolution, which holds true for SPGI results and experimental resolution. This fitting process is then repeated in the time window of 315~fs to 1195~fs; a single time bin at 1055~fs is shown in Fig.~\ref{fig:Spook_vs_COM}~(c). The average FWHM over the time window is 1.58~eV, which is our SPGI spectral resolution. For the center of mass trXAS, the spectral resolution is calculated differently, since the same prominent feature does not have a Gaussian distribution. The FWHM is calculated by fitting the x-ray spectrum for each shot, plotted for a single shot in Fig.~\ref{fig:Spook_vs_COM}~(d), then averaging over all shots to obtain a spectral resolution of 3.05~eV. There is a $48\%$ improvement in spectral resolution in the trXAS measurement; this number is comparable to the improvement in resolution found in trXPS.

\section{trXPS: Carbon $1s$}
\label{App:C1s}

The Carbon $1s$ trXPS is processed with the same procedure as the nitrogen $1s$, except that this data set was acquired at a photon energy scan around 390-400eV, just below the nitrogen $K$-edge. This photon energy was chosen to improve the resolution of the carbon $1s$ electrons without fully ionizing the nitrogen $1s$ electrons. In Fig.~\ref{fig:XPS Carbon 1s}~(b), the Carbon $1s$ trXPS spectra are shown as a 2d map. The theoretical binding energies for the isomer structures are provided in Fig.~\ref{fig:XPS Carbon 1s}~(c); due to the two carbon atoms, there is double the number of binding energy values, resulting in it being even more difficult than the nitrogen $1s$ spectra to resolve individual isomer dynamics.



\makeatletter
\def\bibsection{%
  \par\bigskip
  \hrule
  \vspace{6pt}
}
\makeatother
\nocite{*}
\bibliographystyle{apsrev4-2}
\bibliography{Bibliography}

\end{document}


\title{\color{black} Supplementary Information: Tracking Competing Pathways in Ultrafast Isomerization of a Molecular Cation with Time-Resolved X-ray Spectroscopy}

\newcommand{\UConn}{Department of Physics, University of Connecticut, Storrs, Connecticut 06269, USA}
\newcommand{\UAM}{Departamento de Química, Universidad Autónoma de Madrid, 28049 Madrid, Spain}
\newcommand{\Pulse}{Stanford PULSE Institute, SLAC National Accelerator Laboratory, Menlo Park, CA, USA}
\newcommand{\LCLS}{Linac Coherent Light Source, SLAC National Accelerator
Laboratory, Menlo Park, CA, USA}
\newcommand{\SU}{Department of Applied Physics, Stanford University, Stanford, CA, USA}
\newcommand{\SUC}{Department of Chemistry, Stanford University, Stanford, CA, USA}
\newcommand{\KSU}{J.R. Macdonald Laboratory, Kansas State University, Manhattan, Kansas, USA}
\newcommand{\UAMC}{Institute for Advanced Research in Chemistry (IAdChem), Universidad Autónoma de Madrid, 28049 Madrid, Spain}
\newcommand{\UACond}{Condensed Matter Physics Center (IFIMAC), Universidad Autónoma de Madrid, 28049 Madrid, Spain}
\newcommand{\IM}{Instituto Madrileño de Estudios Avanzados en Nanociencia (IMDEA-Nano), 28049 Madrid, Spain}
\newcommand{\ASU}{Biodesign Institute, Arizona State University, Tempe, Arizona}

\def\thefootnote{*}\footnotetext{These authors contributed equally to this work.}
\def\thefootnote{\dag}\footnotetext{Contact author: cameron.brady@uconn.edu}
\def\thefootnote{\ddag}\footnotetext{Contact author: abraham.alen@uam.es}
\def\thefootnote{\P}\footnotetext{Contact author: aaron.laforge@asu.edu}
\def\thefootnote{\pounds}\footnotetext{Contact author: fernando.martin@uam.es}
\def\thefootnote{\S}\footnotetext{Contact author: nora.berrah@uconn.edu}

\author{Cameron Brady$^{*,\dag}$}
\affiliation{\UConn}

\author{Alen Binu Abraham$^{*,\ddag}$}
\affiliation{\UAM}

\author{Aaron C. Laforge$^\P$}
\affiliation{\UConn}
\affiliation{\ASU}

\author{Stefano M. Cavaletto}
\affiliation{\UAM}

\author{Emily Thierstein}
\affiliation{\Pulse}
\affiliation{\LCLS}
\affiliation{\SU}

\author{Sandra Beauvarlet}
\affiliation{\UConn}
\affiliation{\Pulse}

\author{John T. Walters}
\affiliation{\Pulse}
\affiliation{\LCLS}
\affiliation{\SUC}

\author{Kurtis Borne}
\affiliation{\LCLS}
\affiliation{\KSU}

\author{Razib Obaid}
\affiliation{\LCLS}

\author{Mathew Britton}
\affiliation{\Pulse}
\affiliation{\LCLS}

\author{Erik Isele}
\affiliation{\Pulse}
\affiliation{\LCLS}
\affiliation{\SU}

\author{Jun Wang}
\affiliation{\Pulse}
\affiliation{\LCLS}
\affiliation{\SU}

\author{Vyacheslav Leshchenko}
\affiliation{\LCLS}

\author{Xiang Li}
\affiliation{\LCLS}

\author{Amanda Shackelford}
\affiliation{\LCLS}

\author{James P. Cryan}
\affiliation{\Pulse}
\affiliation{\LCLS}

\author{Sergio Díaz-Tendero}
\affiliation{\UAM}
\affiliation{\UAMC}
\affiliation{\UACond}

\author{Taran Driver}
\affiliation{\Pulse}
\affiliation{\LCLS}

\author{Fernando Martín$^\pounds$}
\affiliation{\UAM}
\affiliation{\IM}

\author{Nora Berrah$^\S$}
\affiliation{\UConn}

\date{December 17, 2026}

\maketitle

\tableofcontents

\clearpage

\section{Gaussian Fits for trXAS and trXPS}
\label{Sec:Gauss}

To extract shifts in the experimental trXAS spectra at early time delays, Gaussian fits are used to track the motion of the oscillating absorption. Each delay bin of the time-resolved spectra is fitted with three Gaussians:

\begin{equation}
F(x) = A_{1} \exp{\left(-\frac{(x-x_1)^2}{2\sigma_1^{2}}\right)}+A_{2}\exp{\left(-\frac{(x-x_2)^2}{2\sigma_2^{2}}\right)}+A_{3}\exp{\left(-\frac{(x-x_3)^2}{2\sigma_3^{2}}\right)}
\end{equation}

\begin{figure}[!htb]
    \centering
    \includegraphics[width=0.9\linewidth]{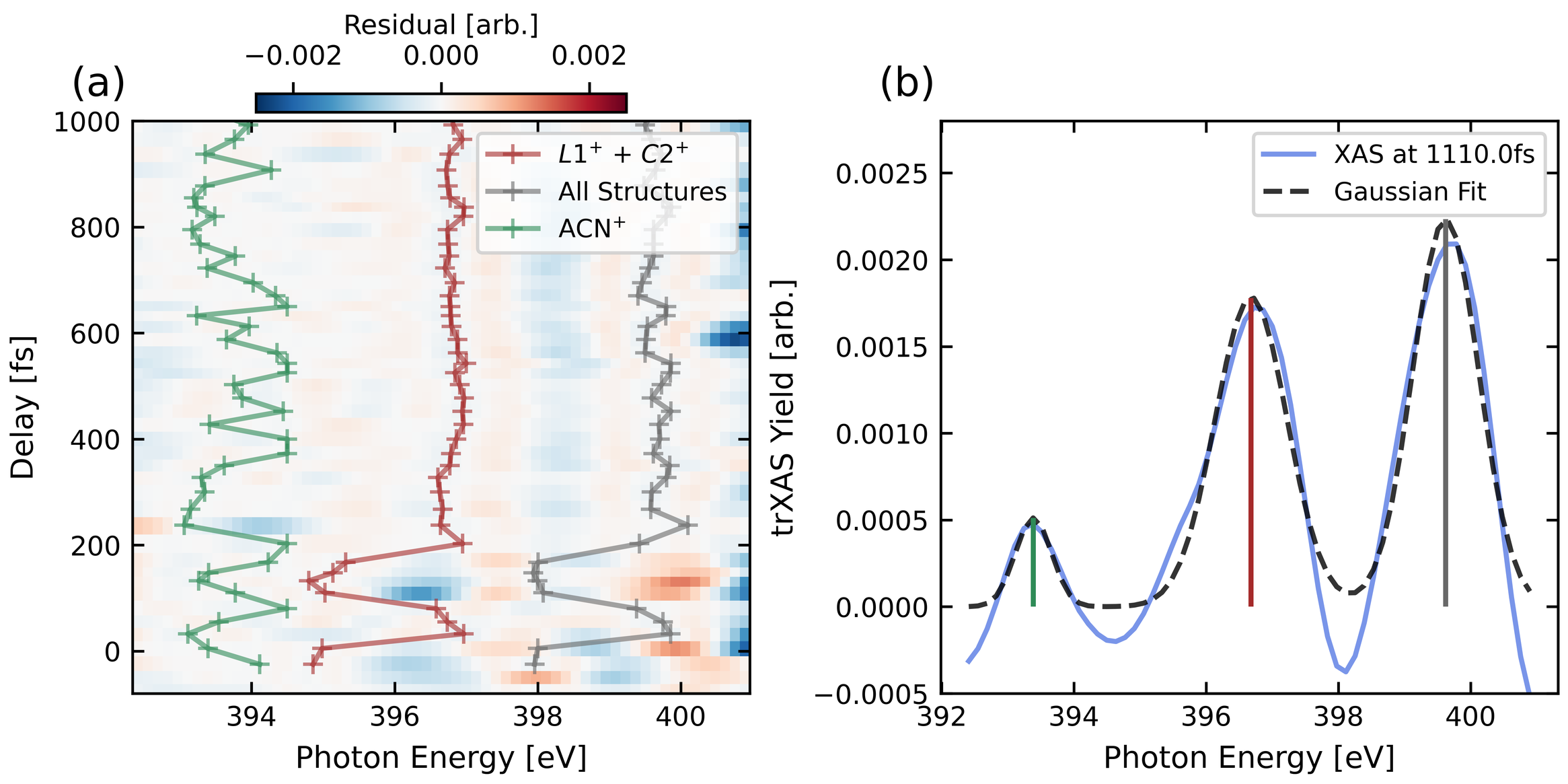}
    \caption{Gaussian fits for experimental trXAS spectra. (a) 2-dimensional residual map between experimental spectra and fits, with a gray line for the expected Gaussian value of the all-structure region, a brown line for the L1$^{+}$+C2$^{+}$ region, and a green line for ACN$^{+}$. (b) 1-dimensional absorption spectrum with the double Gaussian fit.}
    \label{fig:XAS_Gaussian}
\end{figure}

Here, the expected Gaussian values $x_1$, $x_2$, and $x_3$ are used to track the oscillations in absorption within the first 200~fs. The expected values are bound in order to not overlap or fit outside the observed range of photon energies. The 2-dimensional residual between the fit is shown in Fig.~\ref{fig:XAS_Gaussian}~(a), with the expected Gaussian values plotted as a function of delay. 1-dimensional absorption spectra are plotted in blue in Fig.~\ref{fig:XAS_Gaussian}~(b), at the delay windows of 1135~fs. The Gaussian fit is shown as the dashed black line, while the experimental spectrum is shown in blue. The expected values are plotted as a function of delay in the main text Fig.~\crossdocref{fig:XAS fig}~(e), (f), and (g).

\begin{figure}[!htb]
    \centering
    \includegraphics[width=0.9\linewidth]{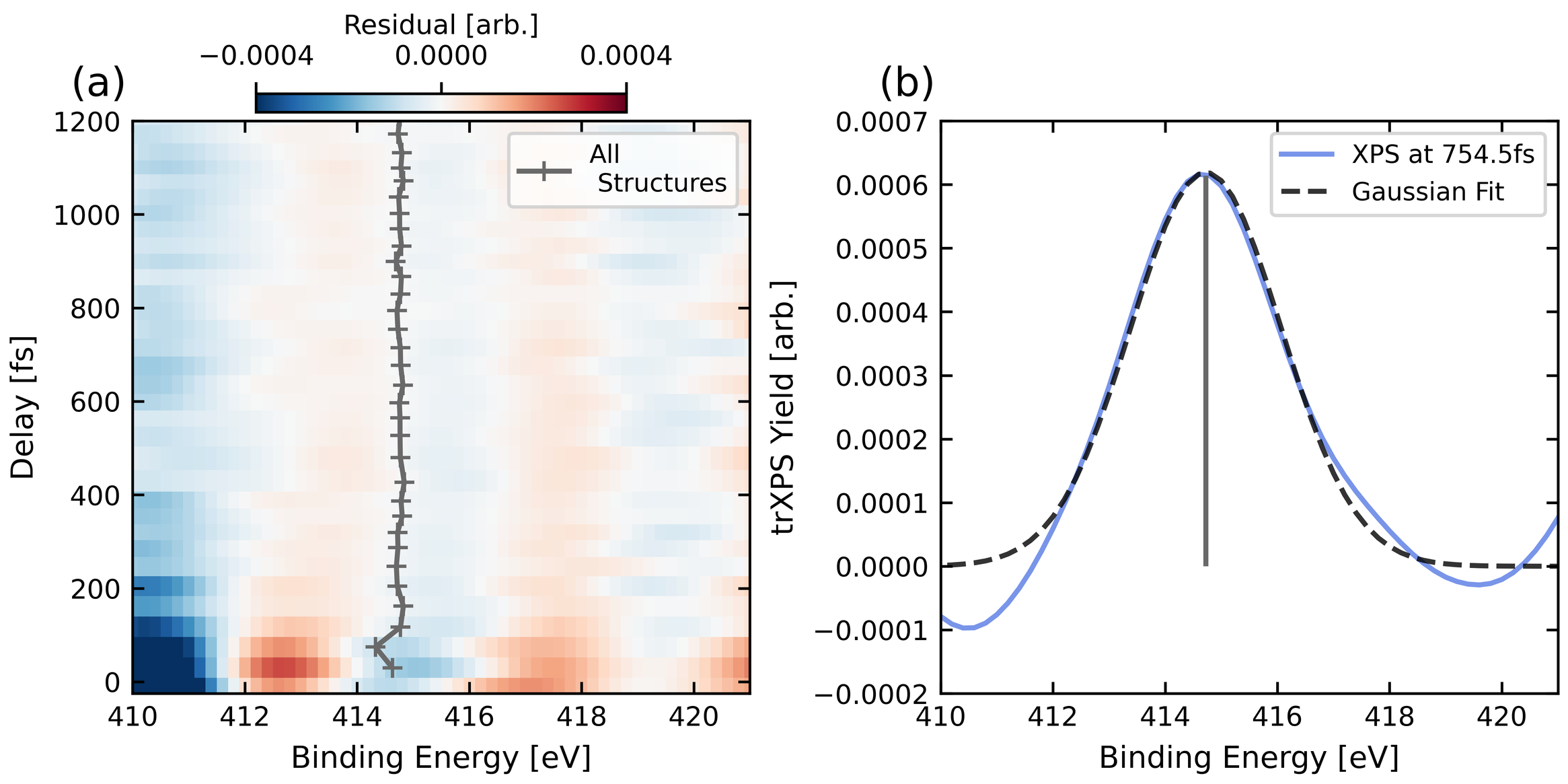}
    \caption{Gaussian fits for trXPS spectra. (a) 2-dimensional residual map between experimental spectra and fits, with gray line for expected Gaussian value. (b) 1-dimensional XPS spectrum with one Gaussian fit, with the gray line marking the expected value.}
    \label{fig:XPS_Gaussian}
\end{figure}

The Gaussian fits for the trXPS are simpler, requiring only one Gaussian per delay window for fitting. The expected value of the Gaussian is bounded to the region around the cation feature in the trXPS. The 2-dimensional residual is shown in Fig.~\ref{fig:XPS_Gaussian}~(a), with a 1-dimensional fit for one delay in Fig.~\ref{fig:XPS_Gaussian}~(b). The expected values of these fits are used to compare to theory in the main text Fig.~\crossdocref{fig:XPS_N1s}~(g), (e), and (h). 

\section{Hyperparameter Selection}
\label{Sec:Hyper}

To optimize the hyperparameters in the linear regression model used by SDGI, 5-fold cross-validation is employed~\cite{Hastie_2009}. The correct tuning of hyperparameters in a linear regression model is inherently important to reduce error within the model~\cite{Neumaier_1998}. Regularization in linear regression can help control overfitting by adding a penalty term to both the Manhattan norm of $\boldsymbol{x}$ and the Euclidean norm of $\boldsymbol{L}\boldsymbol{x}$. This penalty factor is what is referred to as a hyperparameter. 

The following procedure for 5-fold cross-validation is performed on each delay bin. The dataset is partitioned into `training' and `testing' subsets; a model for the electron yield can be generated with the `training' data and compared to the `unseen' data in the `testing' set. This is achieved by comparing the modeled electron yield from $Ax$ to the experimental electron yield $b$, which is quantified by a cost function shown in Eq.~\ref{eq:Pos}. This procedure is repeated with new resampling of the `training' and `testing' sets to reduce sampling noise. The cost function is averaged over these `folds' of resampled data, which is our metric of model performance with a given set of hyperparameters. This procedure is performed over a grid of hyperparameters, with the minimization of the calculated cost function corresponding to the optimized hyperparameters. The chosen cost function for our validation techniques is the Poisson log likelihood, where $j$ is each shot index~\cite{Taboga_2026}:

\begin{equation}
\label{eq:Pos}
\sum_{j}A_{j}x+\sum_{j}\ln(b_{j}!)-\sum_{j}\ln(A_{j}x)b_{j}
\end{equation}

\begin{figure}
    \centering
    \includegraphics[width=0.9\linewidth]{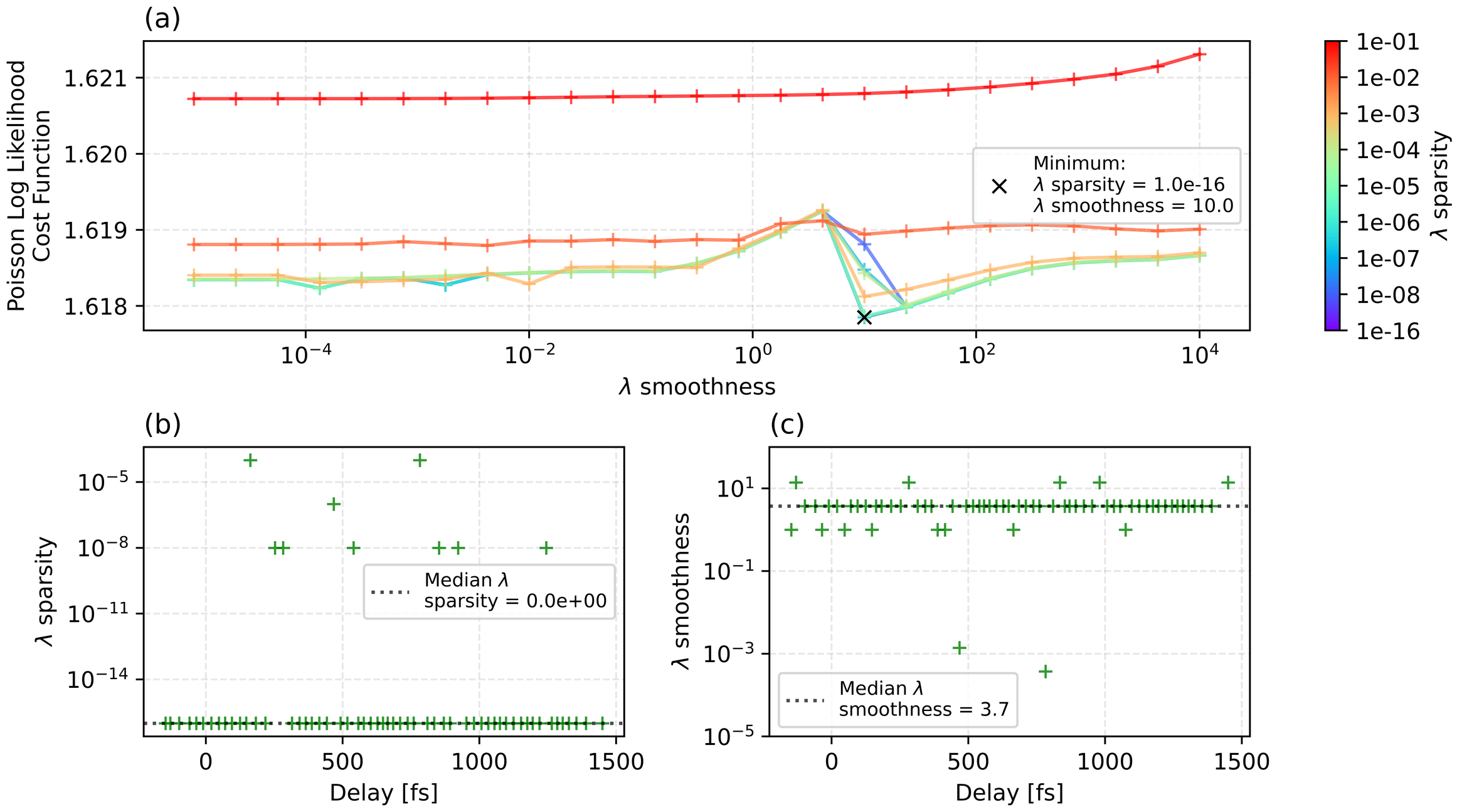}
    \caption{Hyperparameter optimization with 5-fold cross validation (a) Validation results for x-ray-only shots: the Poisson log-likelihood cost function is plotted for a 2-dimensional scan of the smoothness and sparsity hyperparameters to find the minimum error solution, which is indicated by the x. (b) The same method is used for IR-pumped shots; the ideal hyperparameters are plotted here for sparsity on a log-based scale for each delay set. (c) The smoothness parameter is also found for each delay; these ideal hyperparameters are used for each spectrum reconstruction for the trXAS. The median hyperparameter over all time bins and the probe spectrum is indicated with the dashed black line for both sparsity and smoothness.}
    \label{fig:K-fold}
\end{figure}

In Figure~\ref{fig:K-fold}~(a), the cross-validation results are plotted for the probe-only shots for the nitrogen XAS data set. The cost function is plotted as a function of the smoothness hyperparameter, and each line represents a different sparsity hyperparameter; the minimum value is indicated with an x, showing the optimized hyperparameters. This method is run on each separate delay bin of the pump-probe shots; the optimized hyperparameters found are in Fig.~\ref{fig:K-fold}~(b) for sparsity and (c) for smoothness. We then use the median hyperparameter to calculate the reconstruction for each delay bin and probe-only spectrum. This method of optimization is also used for the trXPS data. 

\section{Arrival Time Monitor Correction: Temporal Resolution}
\label{Sec:ATM}

To compensate for the shot-to-shot timing jitter between the accelerator-based FEL and the optical laser, which would otherwise dominate the temporal resolution of the pump-probe measurement, a single-shot x-ray-optical cross-correlator is used to determine the relative arrival time of each shot \cite{Schorb_2012}. The target consists of a thin GaAs film on a thin SiO$_{2}$ layer supported by a Si wafer. The optical beam is incident normal to the film, while the x-ray beam is incident at 20$^{\circ}$ from the surface normal. Absorption of the x-ray pulse excites free carriers in the GaAs, modifying its complex refractive index and hence the reflectivity of the optical probe. Because the two beams are non-collinear, the x-ray pulse arrives at different transverse positions across the optically illuminated spot at different times, so the relative arrival time of the two pulses is encoded in the spatial position of the resulting reflectivity edge. The reflected optical spot is imaged onto a CCD camera, and the edge position is extracted on a shot-by-shot basis by convolving the projected line-out with the derivative of a Gaussian and locating the extremum, i.e., the steepest point of the transition. The pixel-to-time calibration is obtained by scanning the optical pulse timing in known steps and recording the corresponding edge positions; a linear fit to this scan gives 5~fs per pixel. Each shot is then assigned a corrected relative delay and re-binned into new delay bins for analysis.

\begin{figure}
    \centering
    \includegraphics[width=0.9\linewidth]{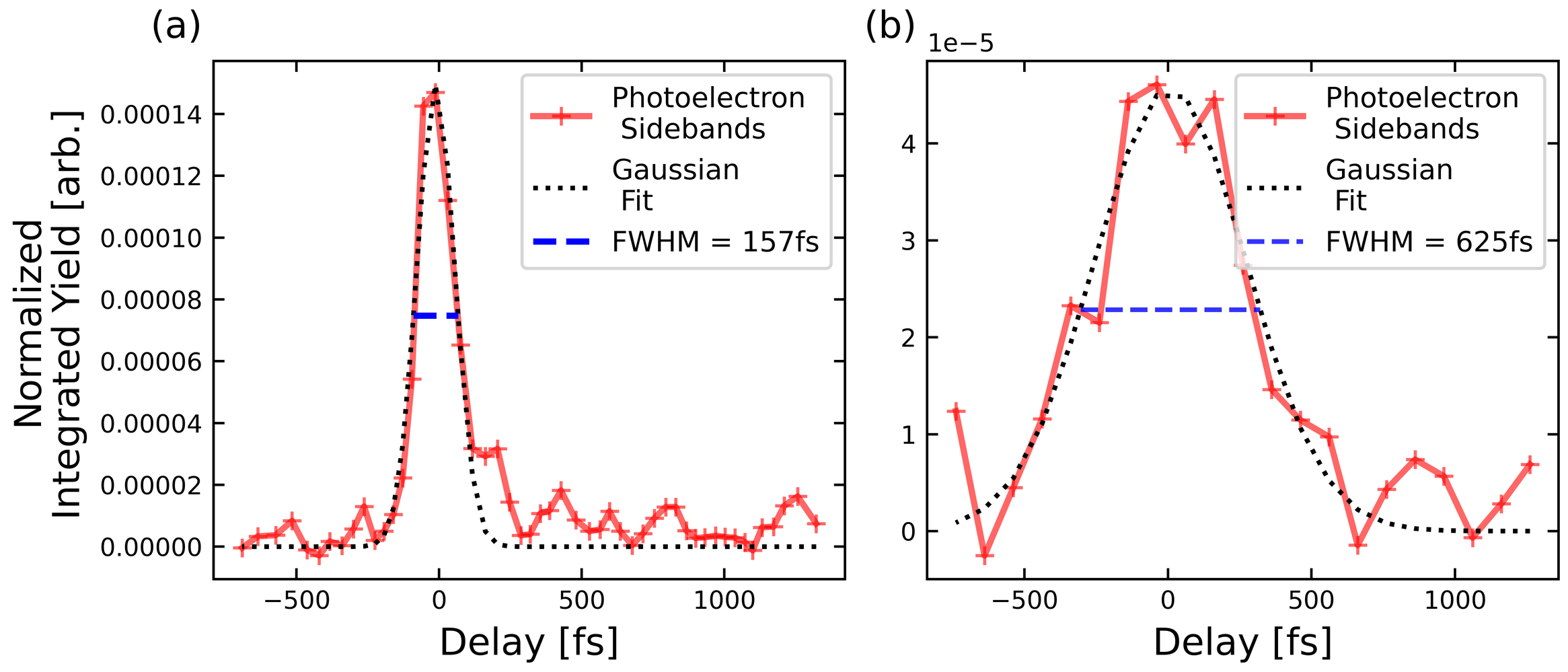}
    \caption{Photoelectron sideband background shows a Gaussian shape due to pump-probe overlap. (a) Arrival time monitor-corrected nitrogen trXPS. (b) Uncorrected nitrogen trXPS. }
    \label{fig:Sidebands}
\end{figure}

The temporal resolution is estimated by fitting the photoelectron sideband background in the trXPS to a Gaussian distribution and extracting the FWHM. In Fig.~\ref{fig:Sidebands}, the sideband background is fit for both the uncorrected and the arrival-time-corrected data. The uncorrected background in Fig.~\ref{fig:Sidebands}~(b) is very broad, with a FWHM of 625~fs. After temporal correction, Fig.~\ref{fig:Sidebands}~(a) shows a considerably narrower distribution with a FWHM of 157~fs, a factor of 4.4 reduction in the measured cross-correlation width. Note that this width is a convolution of the x-ray pulse duration, the IR pulse duration, and the intrinsic resolution of the arrival time monitor, and therefore represents an upper limit on the temporal resolution.

\section{Error Estimation}
\label{Sec:error}

\begin{figure}
    \centering
    \includegraphics[width=1\linewidth]{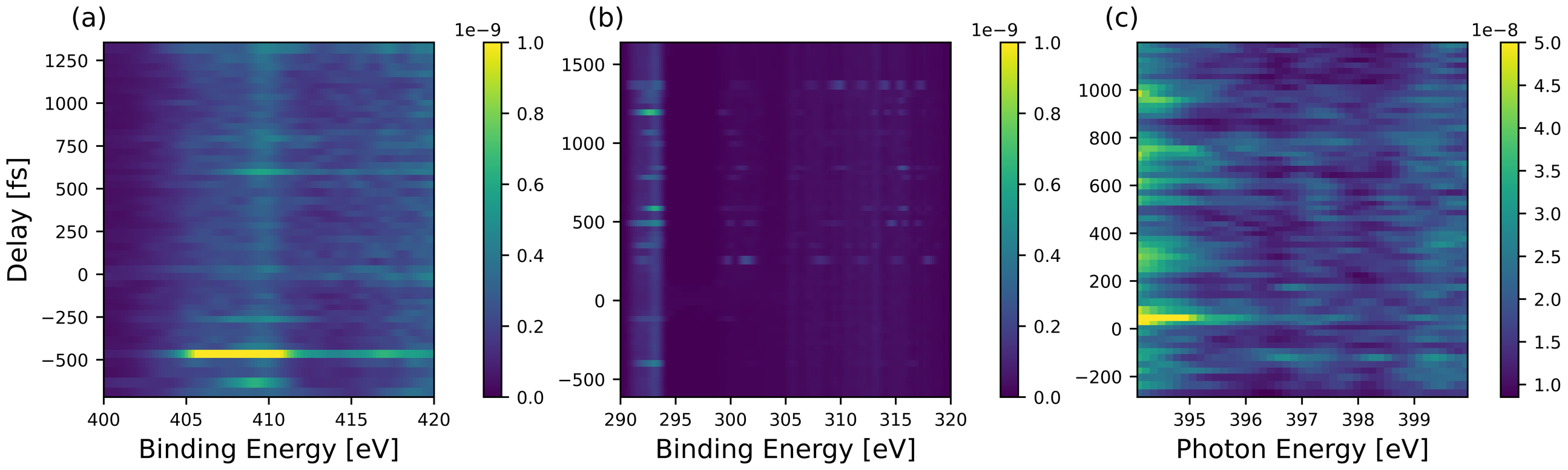}
    \caption{ 2-dimensonal maps of variance calculated by jackknife error bars. (a) nitrogen trXPS. (b) carbon trXPS. (c) nitrogen trXAS.}
    \label{fig:error}
\end{figure}

Jackknife error estimation is used to calculate error bars for the correlation spectrum built from the SDGI results. Here we used the delete-m Jackknife method~\cite{Busing_1999}, which finds variance by repeatedly calculating the spectrum and leaving out one group of data. For each time bin of data, we separate the shots randomly into 100 evenly sized groups. Then the SDGI for each spectrum is calculated 100 times by removing 1 of the groups each time. The variance is then calculated over the 100 different SDGI solutions; this variance is used to calculate the standard deviation for the error bars. The two-dimensional variance maps for trXAS and trXPS spectra are shown in Fig.~\ref{fig:error}. These variance values are summed in the region of interest to create error bars for yield plots in the main text Fig.~\crossdocref{fig:XAS lineouts}~(a). 

\section{trXPS: Photoelectron Sidebands}
\label{Sec:Sidebands}

In the 2-dimensional trXPS maps for both nitrogen and carbon $1s$, a background feature emerges around time zero. We attribute this feature to photoelectron sidebands that occur due to the overlap and simultaneous absorption of the IR pump and the x-ray probe photons, which will cause a shift in kinetic energy from the photoionization. The primary evidence for this is presented in Fig.~\ref{fig:Sidebands}, where the integrated yield of the background as a function of pump-probe delay displays a Gaussian distribution centered around time zero. This effect has also been imaged in other trXPS experiments and is referred to as the laser dressing area~\cite{Rivas_2026}. 

\begin{figure}
    \centering
    \includegraphics[width=0.8\linewidth]{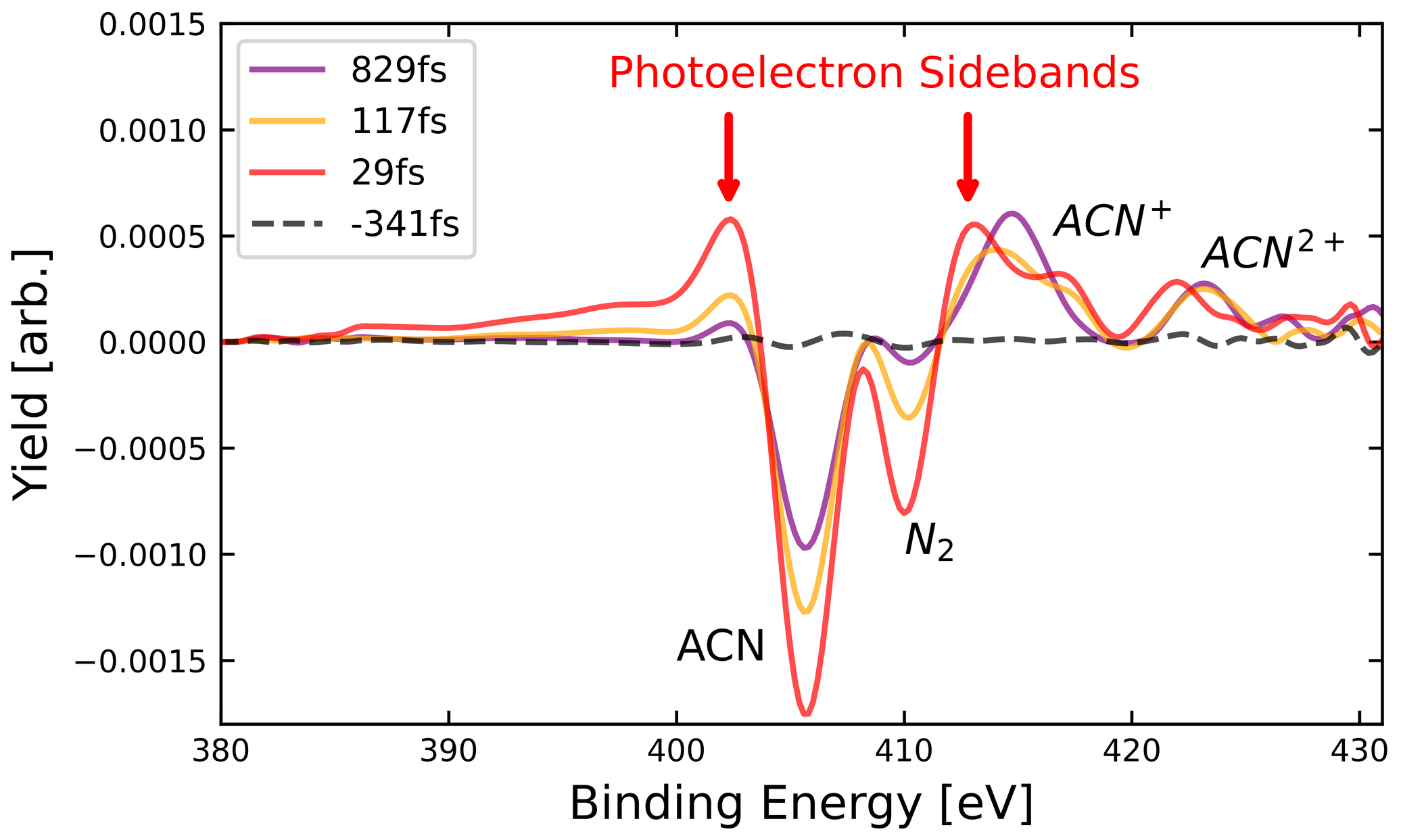}
    \caption{Nitrogen 1s binding energy spectra at the delay windows of $-341$~fs (black), 29~fs (red), 117~fs (yellow), and 829~fs (purple). The red spectrum close to time zero shows the increase in background caused by the photoelectron sidebands.}
    \label{fig:sidebands_1d}
\end{figure}

The 1-dimensional Nitrogen $1s$ binding energy spectra at different delay windows are shown in Fig.~\ref{fig:sidebands_1d}. These spectra have had the x-ray probe subtracted, which causes the negative yield for the neutral ACN and N$_{2}$. The black dotted line is at a negative delay of 341~fs; this is an unpumped system, which gives it zero yield. The colored spectra are at the labeled delay points, with the red spectrum being right after time zero, which is where we expect to see the rise in sidebands due to the pump and probe pulses overlapping. The red spectra here show the increase in background as well as a decrease in the neutrals ACN and N$_{2}$. This increase and depletion are a result of the electrons being shifted in kinetic energy by the simultaneous absorption of an IR photon.

\section{Molecular dynamics simulations}
\label{Sec:MD simulations}
Ab initio molecular dynamics (AIMD) simulations were performed using the Atom-Centered Density
Matrix Propagation (ADMP) method as implemented in \textit{Gaussian 16}. The B3LYP functional along with the 6-31++G(d,p) basis set was employed to preform the simulations. The ADMP method allows the nuclear and electronic degrees of freedom to be propagated simultaneously by evolving the density matrix over time, avoiding the need to perform a full self-consistent field (SCF) convergence at each time step. The simulations were controlled by several internal parameters. One of the most important parameters is the nuclear kinetic energy parameter \texttt{(NKE)}, i.e., the initial nuclear kinetic energy that defines the system's internal energy and effective temperature. Simulations were performed for different values of the nuclear kinetic energy, which represents the vibrational energy deposited on the molecule during the pump step. To ensure a statistically meaningful sampling, 500 different trajectories were generated and propagated to $t_{\mathrm{max}} = 1$~ps for each chosen value of internal energy. 

\subsection{Tracking the evolution of different isomers}

\begin{figure}[!htbp]
    \centering
    \includegraphics[width=0.9\textwidth]{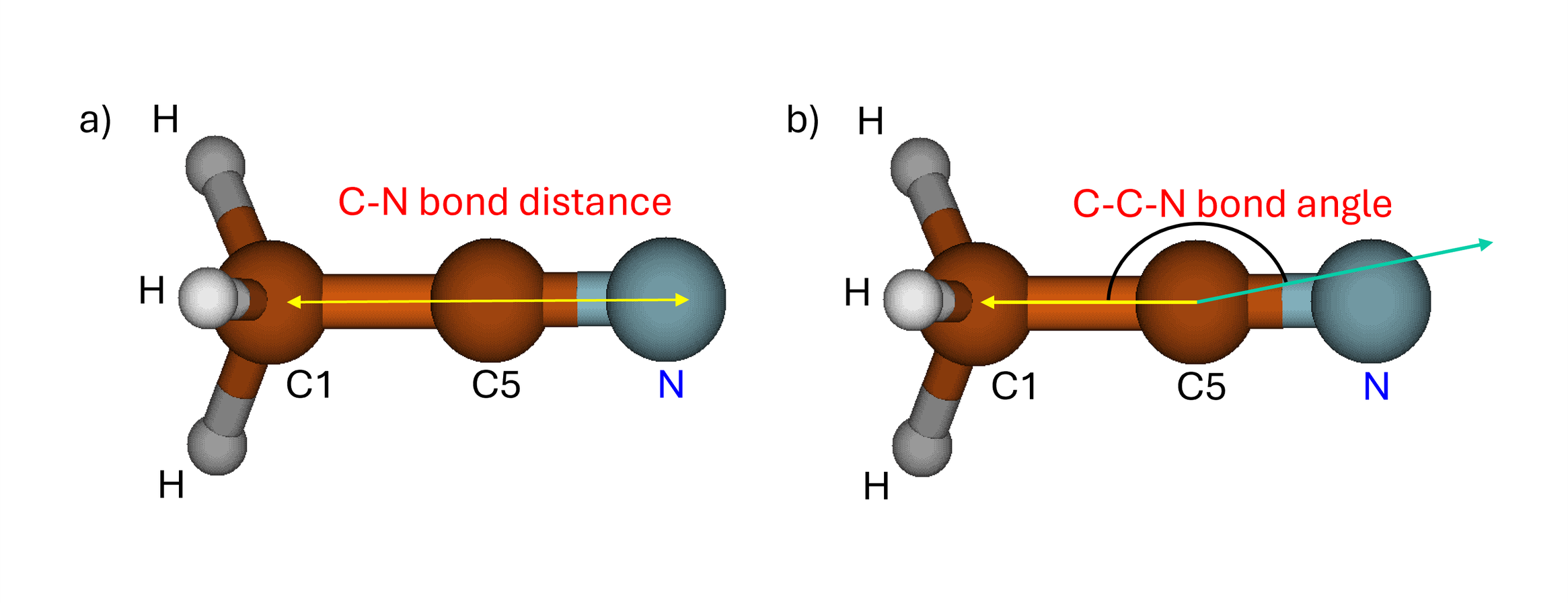}
    \caption{%
        Atom-labeling scheme used to track the structural evolution of ionized acetonitrile (ACN$^{+}$) during molecular dynamics simulations. (a) The C--N bond distance is measured between atoms C1 and N. (b) The C--C--N bond angle is defined as the angle between atoms C1, C5, and N. These geometrical descriptors are used to quantify bond migration, bending, and ring formation during the isomerization dynamics.
    }
    \label{fig:bond_geom}
\end{figure}

To quantitatively characterize the structural evolution of ACN$^+$ during isomerization, we monitored two key geometric parameters: the C--N bond distance and the C--C--N bond angle. These quantities serve as markers for identifying transitions between different isomeric structures. Fig.~\ref{fig:bond_geom} illustrates the labeling convention used throughout this analysis. The C--N bond distance is defined as the distance between atoms C1 and N, while the C--C--N bond angle is the angle formed by atoms C1, C5, and N. By tracking these values over time for each trajectory, we assign the different structures appearing in time during the simulation to the reference geometries (ACN$^+$, L1$^+$, Cyclic, and L2$^+$) identified in Fig.~\crossdocref{fig:PES} in the main text as local minima of the ground-state potential energy surface (PES). Thereby, we identify the time at which distinct geometries are generated during the isomerization dynamics.

\subsubsection{Classification of isomeric structures based on the C--N bond distance}

To analyze the different isomerization events, we focused only on the trajectories for which the molecule remains as a single fragment throughout the simulations. As a first step, we examined the time-resolved evolution of the C1--N bond distance in order to distinguish the canonical nitrile structures (CCN-type, ACN$^{+}$ or L1$^{+}$) from the isonitrile configuration (CNC-type, L2$^{+}$ or Cyclic). This analysis was performed by tracking the bond distance between atoms C1 and N across each trajectory, assigning the geometry to one of the reference structures based on the following criteria:
\begin{itemize}
    \item A C1--N bond length greater than $\approx$ 2.0–2.5~\AA{} was used to identify structures consistent with ACN$^{+}$ or L1$^{+}$, where the nitrogen remains at the terminal position of a linear structure.
    \item A C1--N bond length shorter than 1.5~\AA{} was indicative of L2$^{+}$ or Cyclic structure formation, with the nitrogen atom moving away from the equilibrium CCN configuration. 
\end{itemize}

\begin{figure}[h]
    \centering
    \includegraphics[width=1\textwidth]{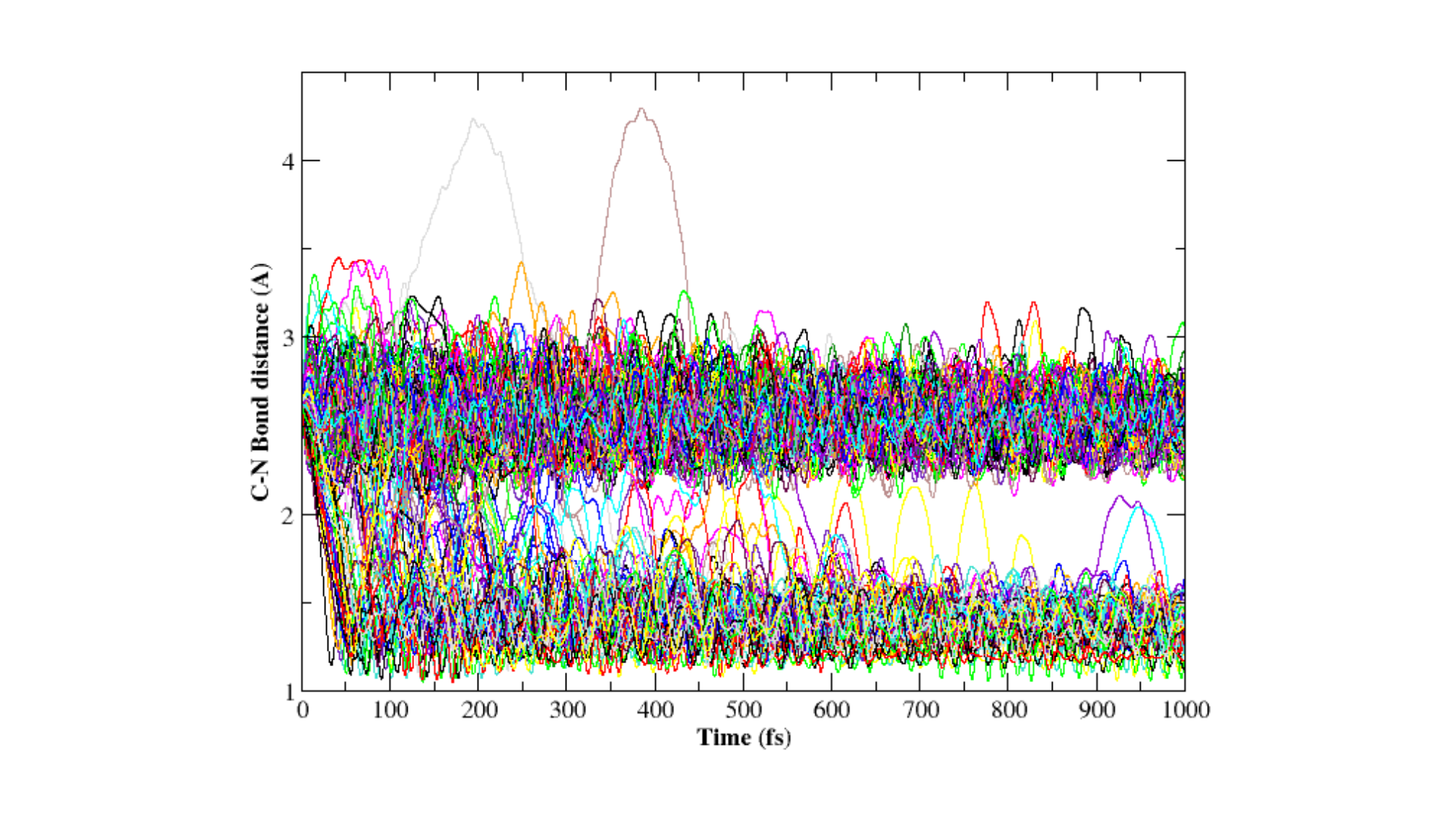}
    \caption{%
        Time evolution of the C1--N bond distance across the 216 single-fragment trajectories at 10~eV internal energy, grouped by structural classification. ACN$^{+}$ and L1$^+$ trajectories: the C--N bond length remains consistently large ($\sim$ 2.0–2.5~\AA). There is a significant amount of trajectories where the C--N bond length decreases to $\sim$ 1.0–1.5~\AA, indicating a structural change from linear ACN$^{+}$ to either cyclic or L2$^{+}$ isomeric structures.
    }
    \label{fig:cn_time}
\end{figure}

  The evolution of the C1--N bond distance as a function of time for a value of internal energy equal to 10~eV is shown in Fig.~\ref{fig:cn_time}

Once the L2$^{+}$ and Cyclic structures were excluded based on C1--N bond distance, the remaining single-fragment trajectories were further analyzed to distinguish between ACN$^{+}$ and L1$^{+}$. Both of these structures share a similar linear geometry and comparable C1--N bond lengths, making them indistinguishable based on bond distance alone. However, they differ based on the position of the hydrogen atoms: in L1$^{+}$ structures, one hydrogen atom has migrated from the methyl group (C1) to the nitrogen atom. We thus employed a hydrogen-counting script to identify the number of hydrogen atoms covalently bonded to the C1 carbon atom at each time in the simulation. This classification method is based on standard covalent bonding thresholds (typically using a C--H bond cutoff of around 1.1~\AA{})~\cite{Alkorta1998} using this approach:
\begin{itemize}
    \item Structures where C1 remains bonded to three hydrogen atoms were classified as ACN$^{+}$.
    \item Structures in which C1 has only two bonded hydrogen atoms were assigned as L1$^{+}$, indicating a completed hydrogen-migration step.
\end{itemize}

\subsubsection{Classification of L2$^{+}$ and cyclic structures based on the C--C--N bond angle}

To further distinguish L2$^{+}$ and cyclic structures, we examined the time evolution of the C–C–N bond angle across all the single-fragment trajectories. In linear structures such as ACN$^{+}$ and L1$^{+}$, the C--C--N angle remains close to $180^\circ$. The formation of triangular species (e.g., C1$^{+}$, C2$^{+}$, and C3$^{+}$) results in a reduced angle (less than $60^\circ$). Angles close to $0^\circ$ instead denote the L2$^{+}$ linear structure in which the position of one carbon and one nitrogen atoms swapped.

  Based on the behavior of the C--C--N angle, we assigned the geometries spanned during each trajectory to the reference geometries previously identified based on the following criteria:
\begin{itemize}
    \item Cyclic intermediates: Angles fluctuating within the range of $30^\circ$–$60^\circ$ indicate cyclic structures (e.g., C1$^{+}$, C2$^{+}$, C3$^{+}$).
    \item CNC-type isomers: Angles dropping below $30^\circ$ signal a complete rearrangement into the linear C--N--C form (L2$^{+}$).
\end{itemize}

\begin{figure}[h!]
    \centering
    \includegraphics[width=1\textwidth]{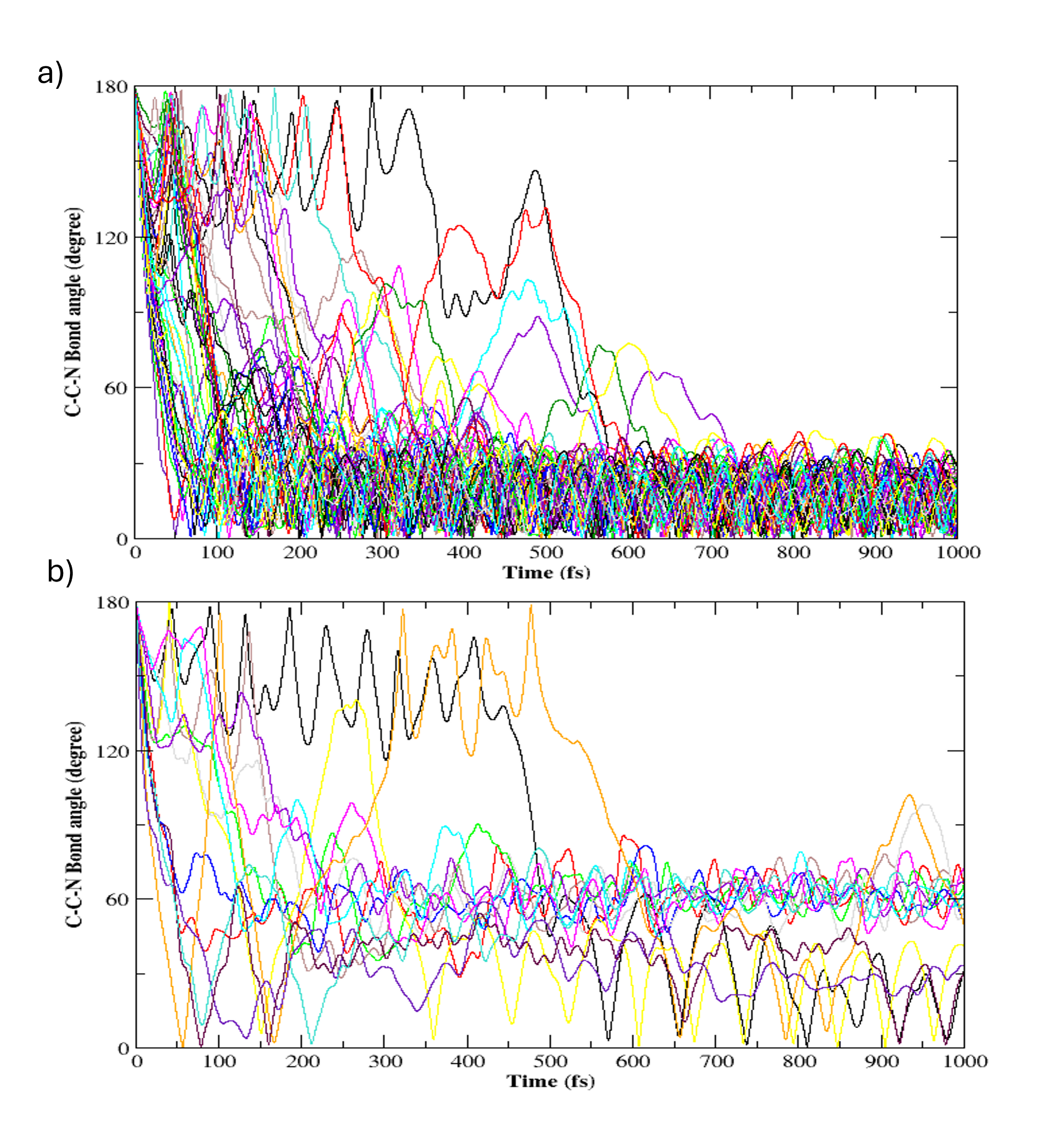}
    \caption{%
        Time evolution of the C--C--N bond angle in trajectories identified as containing either L2$^{+}$ or cyclic geometries at 10~eV. (a) L2$^{+}$ structures: the C--C--N angle drops sharply and stabilizes below $30^\circ$, indicating a rearrangement into a linear CNC configuration. (b) Cyclic structures: the C--C--N angle fluctuates between $30^\circ$ and $60^\circ$, consistent with a triangular geometry.
    }
    \label{fig:ccn_angle}
\end{figure}

  Figure~\ref{fig:ccn_angle} presents the evolution of the C--C--N bond angle for those geometries which, at 1~ps, were assigned to the L2$^{+}$ or to one of the cyclic reference geometries. In Fig.~\ref{fig:ccn_angle}~(a), trajectories corresponding to L2$^{+}$ structures exhibit a sharp decrease in the C--C--N bond angle, stabilizing below $30^\circ$. This is associated with a linear isonitrile (CNC) configuration. Figure~\ref{fig:ccn_angle}~(b) displays trajectories that form cyclic structures. Here, the C--C--N bond angle typically fluctuates between $30^\circ$ and $60^\circ$, consistent with a transient triangular geometry.

  A combined analysis based on C--N bond distance, position of the hydrogen atoms, and C--C--N angle allows us to assign all the geometries appearing in each trajectory to one of the 6 reference structures identified as local minima of the ground-state PES. The same analysis was performed for all the internal energies, allowing us to visualize, for each one of the considered internal-energy values, the isomerization dynamics in terms of the emergence and evolution of the different reference structures.

\subsection{Isomerization dynamics analysis}
To properly model the intense IR pump step, we performed trajectory-based molecular dynamics simulations of singly ionized acetonitrile molecules for different values of internal energy, aiming at identifying a value of the parameter that would allow us to best reproduce the experimental results. Calculations for 7 different values of internal energy were performed (5.0~eV, 7.5~eV, 10.0~eV, 12.5~eV, 15.0~eV, 17.5~eV, and 20.0~eV). For lower values of internal energies (e.g., 5--10~eV), we observed that the molecule remains largely intact, with a high prevalence of single-fragment trajectories. As the internal energy increases beyond 10~eV, the likelihood of dissociation rises sharply, with two-fragment pathways becoming dominant. At even higher energies (above 15~eV), more complex fragmentation patterns emerge, including three- and four-fragment pathways. Lower values of internal energy are therefore better suited to observe the isomerization process within a single fragment.

\begin{figure*}[!htbp]
\includegraphics[width=1\linewidth]{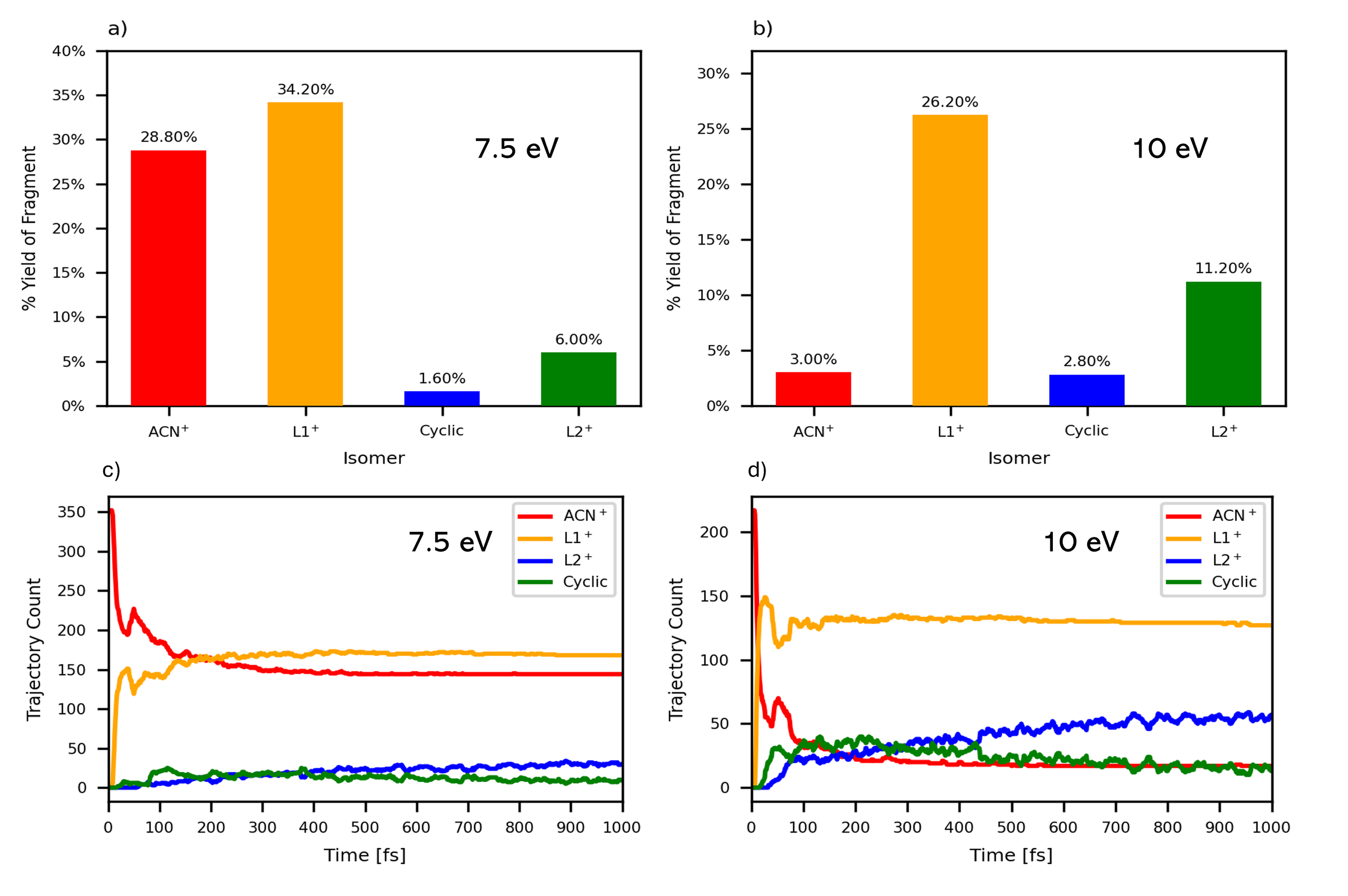}%
\caption{\label{fig:comparison_internal_energy} Distribution of isomeric structures formed in single-fragment trajectories at internal energies of 7.5~eV and 10~eV. The bar charts in panels (a) and (b) depict the percentage yield of each respective isomer ($\text{ACN}^+$, $\text{L1}^+$, Cyclic, and $\text{L2}^+$) at the final step of the dynamics simulations ($t_{\mathrm{max}}=1\,\mathrm{ps}$) and for an internal energy of 7.5~eV and 10~eV, respectively. Panels (c) and (d) present the dynamic evolution of each isomeric structure during the isomerization process averaged over the single-fragment trajectories and for an internal energy of 7.5~eV and 10~eV, respectively. A total of 500 trajectory simulations were performed at each internal energy, and the percentage yields were calculated based on the number of trajectories resulting in each specific isomeric structure at the final step relative to the total number of trajectories. Note that for higher values of internal energy, a significant number of trajectories led to dissociation and thus to the formation of two or more fragments.}
\end{figure*}

  The isomer yields for internal energies of 7.5~eV and 10~eV are shown in Figs.~\ref{fig:comparison_internal_energy}~(a) and \ref{fig:comparison_internal_energy}~(b), since these are the values of internal energy that provide results in closest agreement with the experimental results. Depositing 7.5~eV to 10~eV of internal energy in the acetonitrile molecule using an intense IR pump is in line with results from previous experiments, which have shown that the same experimental setup can produce a significant amount of doubly ionized acetonitrile with an ionization potential of 34~eV~\cite{Diaz_tendero_2026}, well beyond the values of internal energy of 7.5~eV and 10~eV used in our simulations. The trajectories begin in the ACN$^+$ structure, followed by rapid single hydrogen migration that leads to the formation of L1$^+$ within few femtoseconds. The L1$^+$ structure, corresponding to a minimum in the ground-state PES, is favored during the dynamics, as reflected by its high final yield in Figs.~\ref{fig:comparison_internal_energy}~(a) and \ref{fig:comparison_internal_energy}~(b). Following the first hydrogen migration, the trajectories may undergo further rearrangements. A subset of the trajectories progress through cyclic intermediates, typically after 100~fs. The cyclic structures are less frequently visited than the L1$^+$ structure due the energy barrier that needs to be overcome (see the PES in Fig.~\crossdocref{fig:PES} in the main text). The final L2$^+$ structure is observed in a significant amount of trajectories; however, the overall population of L2$^+$ remains lower than that of L1$^+$. \\
  Figures~\ref{fig:comparison_internal_energy}~(a) and \ref{fig:comparison_internal_energy}~(b) present the isomer yields at 1~ps for values of internal energy given by 7.5~eV and 10~eV, respectively. The most noticeable difference between these two panels is the relative yield of ACN$^+$ isomers: ACN$^+$ and L1$^+$ have comparable yields for an internal energy of 7.5~eV, but at 10~eV internal energy, the yield of ACN$^+$ drops significantly compared to that of L1$^+$. The formation of Cyclic and L2$^+$ structures for 10~eV internal energy is also comparably larger than at 7.5~eV internal energy. Figures~\ref{fig:comparison_internal_energy}~(c) and ~\ref{fig:comparison_internal_energy}~(d) present the evolution of the isomeric structures during the 1~ps simulations. We observe that the ACN$^+$ and L1$^+$ structures converge to a stabilized yield within the first 300~fs for both 7.5~eV and 10~eV internal energy. Cyclic structures are formed during the process, but on longer timescales, they show a decrease in their yield accompanied by the formation of L2$^+$ structures. Comparing dynamics simulations performed with an internal energy of 7.5~eV and 10~eV allows us to highlight a significant rise in the relative amount of L1$^+$ structures compared to ACN$^+$ at long time delays for larger internal energies, which in turn leads to a larger relative yield of cyclic and L2$^+$ structures. A larger value of internal energy also speeds up the isomerization process, with L1$^+$ and then subsequent cyclic and L2$^+$ structures emerging earlier during the dynamics for 10~eV than for 7.5~eV internal energy.

  For values of internal energy of 7.5~eV and 10~eV, our simulations provide results in good agreement with the experimental measurements. In particular, the predicted yield ratios of L1$^+$ over ACN$^+$ species at long time delays, equal to $\sim 1.2$ for an internal energy of 7.5~eV and $\sim 8.5$ for an internal energy of 10~eV, are respectively slightly lower and greater than the experimental value of $\sim 4$. This implies that an internal energy lying between these two values can provide a yield ratio best reproducing the experimental results.

\section{trXAS and trXPS simulations}
\label{Sec:Calculations}

Electronic-structure calculations were performed to simulate the spectral features encoded in the XAS and XPS signals monitoring the isomerization dynamics of singly ionized acetonitrile molecules. For the representative structures identified in the molecular dynamics simulations, we computed the core binding/transition energies associated with the ionization/excitation of a 1s core electron, either from the nitrogen or from the carbon sites. The predicted binding/transition energies provide the central energy of the peaks appearing in the XPS/XAS signals. The relative strength of the distinct spectral peaks was quantified by the associated Dyson norms/oscillator strengths, as detailed in Sec.~\ref{Sec:dyson-oscillator}.

\subsection{Electronic-structure calculations and selection of active space}
\label{Sec:electronicstructure}

Electronic-structure calculations were performed using the \textit{OpenMolcas} software~\cite{molcas.1,molcas,LiManni2023}. Calculations were first carried out on the representative structures previously discussed (see Fig.~\crossdocref{fig:PES} in the main text), with optimized geometries obtained at the MP2 level of theory~\cite{Saebo1989,Frisch1990} (see Sec.~\ref{section:coord}). The calculations were subsequently performed also for the geometries obtained from the MD simulations of the previous section, focusing on a few selected, representative trajectories.

\begin{figure*}[!htbp]
\includegraphics[width=1\linewidth]{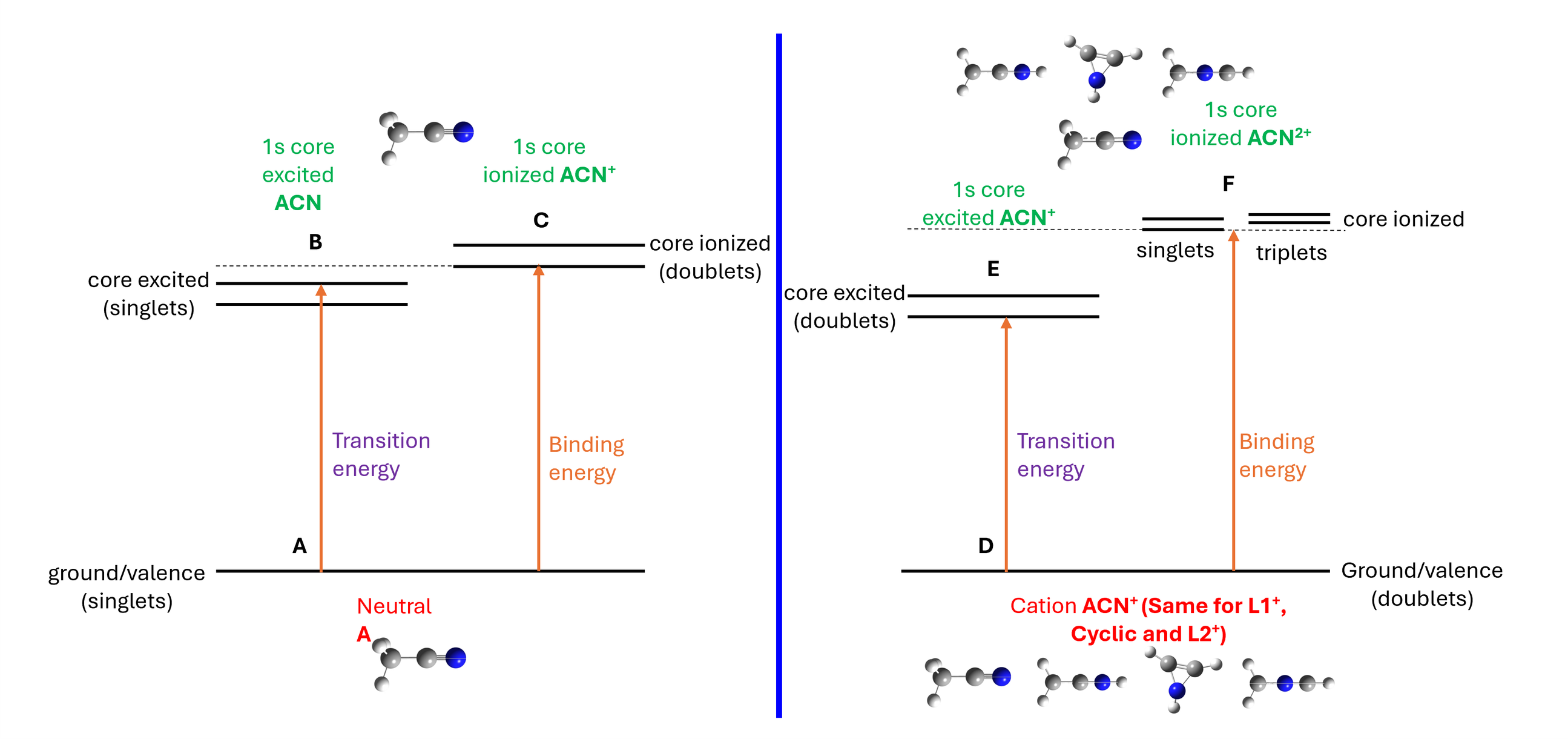}%
\caption{\label{fig:Esc.1} Schematic representation of the states involved in our SA-RASSCF/XMS-RASPT2 electronic-structure calculations. Left: for a neutral molecule, the calculations start from the ground and valence-excited states (A: ACN, singlet states) to the 1s core-excited states (B: ACN, singlet states) or to the 1s core-ionized states (C: ACN$^+$, doublet states). Right: for an initial cation, e.g., ACN$^+$, the calculations start from the ground and valence-excited states (D: ACN$^+$, doublet states) to the 1s core-excited states (E: ACN$^+$, doublet states) or to the 1s core-ionized states (F: ACN$^{2+}$, singlet and triplet states). The calculations provide the core transition energies accessed by XAS as well as the core binding energies accessed by XPS. The states are also employed for the computation of the relevant transition matrix elements.}
\end{figure*}

Our protocol can be visualized in Fig.~\ref{fig:Esc.1} and is detailed below: First, State-Average Complete Active Space Self-Consistent Field (SA-CASSCF) calculations were performed on the neutral (ACN) and IR-generated cationic species (ACN$^+$, L1$^+$, cyclic, and L2$^+$) to identify a suitable active space~\cite{Roos1992,Roos1980CASSCF} for determining the ground and first valence-excited states (A and D in Fig.~\ref{fig:Esc.1}). Second, the State-Average Restricted Active Space Self-Consistent Field (SA-RASSCF) method~\cite{RASSCF} was employed to obtain the core-ionized/excited states and compute the associated transition energies and dipole-moment matrix elements. To perform these calculations, the relevant core 1s orbital(s) involved in the core-ionization/excitation were assigned to the RAS1 subspace, while a suitable set of $\sigma/\sigma^*$ and $\pi/\pi^*$ orbitals were assigned to the RAS2. The core-excited states (B and E in Fig.~\ref{fig:Esc.1}) and the core-ionized states (C and F in Fig.~\ref{fig:Esc.1}) were computed by enforcing a single hole in the RAS1~\cite{LiManni2023}, with the total number of electrons in the active space and the spin multiplicity properly set for describing core excitation vs.\ core ionization. In order to compute the matrix elements necessary for the simulation of the XPS and XAS signals, also the ground and valence-excited states of the initial species (A and D in Fig.~\ref{fig:Esc.1}) were recomputed at the same SA-RASSCF level of theory without enforcing any hole in the RAS1. Finally, in order to account for dynamic electron correlation effects, perturbative corrections on ground, valence, core-excited and core-ionized states were included using the Extended Multi-State Restricted Active Space Second-Order Perturbation Theory (XMS-RASPT2) approach~\cite{CASPT2,CASPT2.1,XMS}, with an IPEA of 0.0 and an imaginary shift of 0.2. The cc-pVTZ basis was used throughout.

\begin{figure}[H]
    \includegraphics[width=0.95\textwidth]{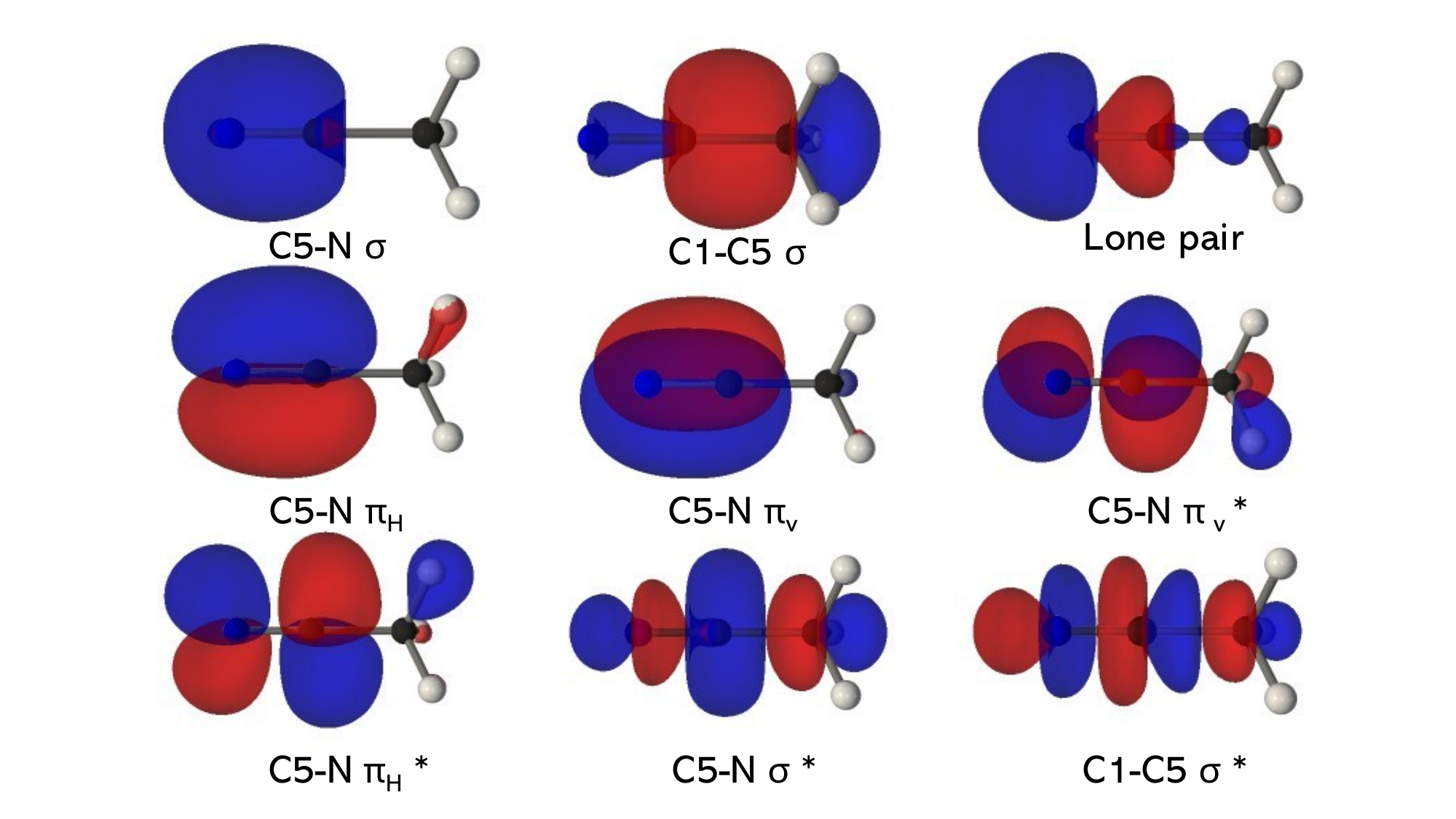}
    \caption{%
        Orbitals included in the RAS2 for the SA-RASSCF/XMS-RASPT2 calculations on neutral acetonitrile. The captions use the same atom labeling scheme presented in Fig.~\ref{fig:bond_geom}, where the methyl carbon is labeled as C1, the central carbon as C5, and the nitrogen as N. 
    }
    \label{fig:active_space}
\end{figure}

\begin{figure}[h!]
    \includegraphics[width=0.95\textwidth]{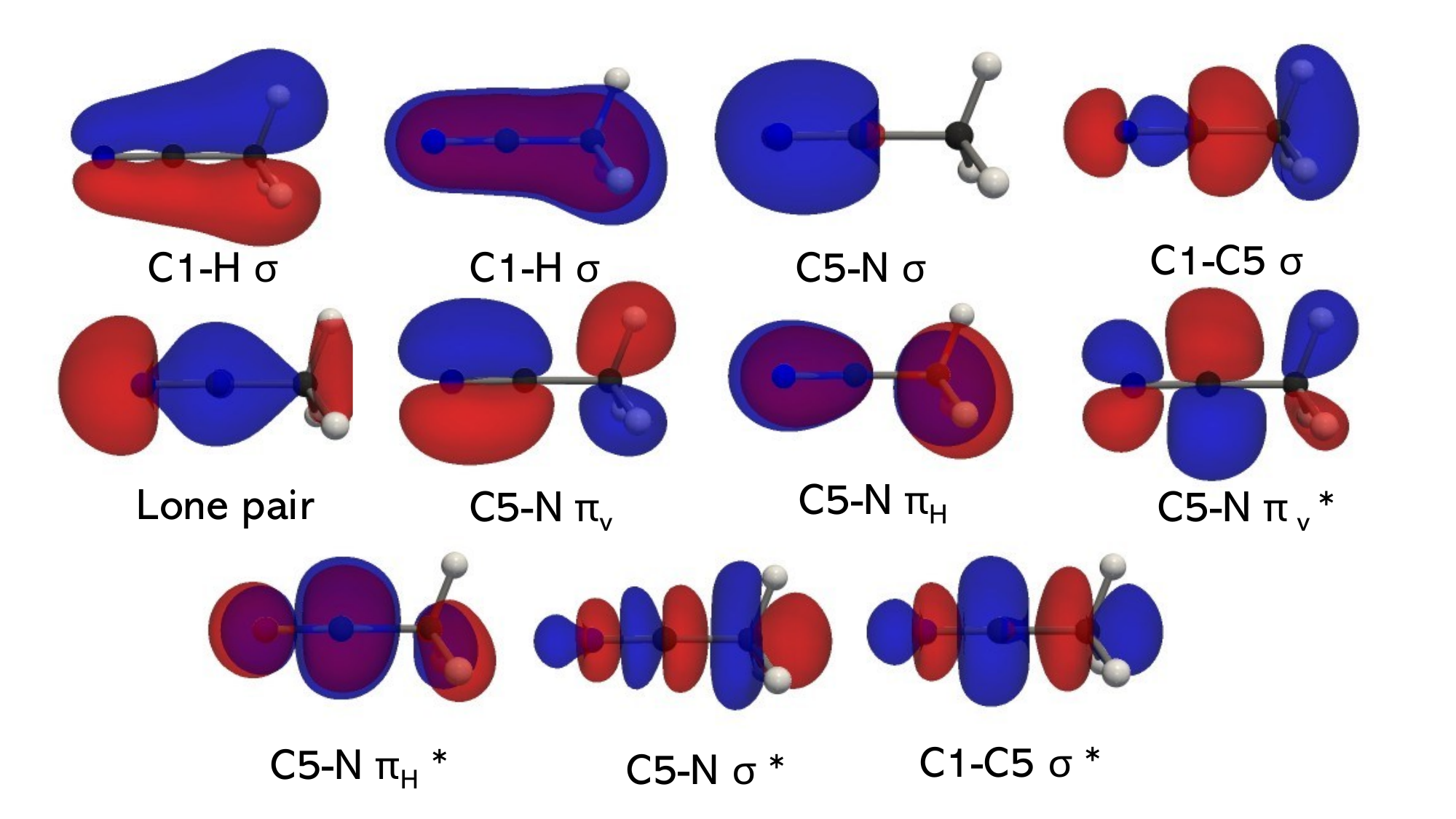}
    \caption{%
        Orbitals included in the RAS2 for the SA-RASSCF/XMS-RASPT2 calculations on the singly ionized ACN$^{+}$ structure. The captions use the same atom labeling scheme presented in Fig.~\ref{fig:bond_geom}, where the methyl carbon is labeled as C1, the central carbon as C5, and the nitrogen as N.
    }
    \label{fig:acnplus_orbitals}
\end{figure}

  To calculate the matrix elements between ground/valence-excited states and core-excited/core-ionized states, the same size of active space (RAS1 and RAS2) has to be employed for each set of calculations. Furthermore, to minimize possible errors, it is advisable that the orbitals used in each set of calculations be as close as possible to each other. For each specific structure, different SA-RASSCF calculations were performed, carefully varying the size of the active space to ensure that the orbitals necessary for both the ground/valence-excited and the core-excited/core-ionized states were included. Figures~\ref{fig:active_space} and \ref{fig:acnplus_orbitals} depict the relevant orbitals included in the RAS2 for the neutral ACN structure and the singly ionized ACN$^+$ structure, respectively. For neutral ACN (Fig.~\ref{fig:active_space}), the 9 orbitals included in the RAS2 are given by 4 $\sigma$/$\sigma^*$ orbitals, 4 $\pi$/$\pi^*$ orbitals at the C--C and C--N bonds, and a lone pair orbital at the nitrogen atom. For singly ionized ACN$^+$ (Fig.~\ref{fig:acnplus_orbitals}), the 11 orbitals included in the RAS2 are instead given by 4 $\sigma$/$\sigma^*$ orbitals, 4 $\pi$/$\pi^*$ orbitals at the C--C and C--N bonds, 2 $\sigma$ orbitals at the C--H bonds, and one non-bonding orbital at the nitrogen atom.

\begin{table}[htbp]
\centering
\renewcommand{\arraystretch}{1.0} 
\caption{Active space and state-averaging parameters for various isomers.}
\label{tab:isomer_active_spaces}
\begin{tabular}{|c|c|c|c|c|}
\hline
\textbf{Isomer} & \textbf{Size of RAS2} & \textbf{Number of electrons} & \makecell{\textbf{Number of states} \\ \textbf{(ground/valence)}} & \makecell{\textbf{Number of states} \\ \textbf{(core-excited/ionized)}} \\ \hline
ACN & 9 & 12 & 6 & 12 \\ \hline
ACN$^+$ & 11 & 15 & 3 & 12 \\ \hline
L1$^+$ & 9 & 11 & 3 & 12 \\ \hline
C1$^+$ & 11 & 15 & 3 & 12 \\ \hline
C2$^+$ & 9 & 11 & 3 & 12 \\ \hline
C3$^+$ & 9 & 11 & 3 & 12 \\ \hline
L2$^+$ & 10 & 13 & 3 & 12 \\ \hline
Trajectory & 11 & 15 & 3 & 12 \\ \hline
\end{tabular}
\end{table}

  For all other representative structures, similar tests were performed in order to obtain the most suitable active space for describing the ground and valence as well as the core-excited or core-ionized electronic states. Table~\ref{tab:isomer_active_spaces} details the active spaces selected for the different isomer structures and employed for the calculations displayed in Figs.~\crossdocref{fig:XPS_N1s}~(c) and \crossdocref{fig:XAS fig}~(c) in the main text. As mentioned in the above discussion, for a given molecular structure, the same size of RAS1 and RAS2 had to be used for the determination of the ground/valence-excited and of the core-excited or core-ionized states. The RAS2 includes the bonding, anti-bonding, and no-bonding orbitals necessary for calculating the different electronic states. For all calculations, the RAS1 always contains one core orbital (nitrogen 1s or one of the carbon 1s orbitals) where, only in case of core-excited or core-ionized states, we enforce the presence of one core hole. The number of electrons in the active space corresponds to the total number of electrons in the RAS1 and RAS2 for the initial neutral (in the case of ACN) or singly ionized (for the IR-pump-generated structures) molecules. This is the number of electrons used for the computation of the ground/valence-excited and core-excited states. For core-ionization calculations, the total number of electrons was decreased by one. The number of computed ground/valence-excited states and the number of core-excited/core-ionized states is also provided in Table~\ref{tab:isomer_active_spaces}, as it influences the determination of the orbitals included in the RAS2 within the state-average CASSCF/RASSCF approach. All active spaces were determined after extensive testing to ensure that they were suited for describing both the ground/valence-excited states as well as the core-excited or core-ionized states.

In order to reproduce the trXAS and trXPS spectral features not only for the selected representative isomers, but also for the intermediate and  short-lived structures that appear during the molecular dynamics simulations of the previous section, these electronic-structure calculations were also performed for the geometries predicted by the simulations for a few representative trajectories. This approach was used for Figs.~\crossdocref{fig:XPS_N1s}~(e), \crossdocref{fig:XPS_N1s}~(g), and \crossdocref{fig:XPS_N1s}~(h), as well as for Figs.~\crossdocref{fig:XAS fig}~(e)--\crossdocref{fig:XAS fig}~(g) in the main text. We selected 4 trajectories which remain predominantly in one of the four isomers (ACN$^+$, L1$^+$, C2$^+$, and L2$^+$). For each geometry in each trajectory, we first performed SA-CASSCF calculations to obtain suitable initial orbitals. The size of the active space was set to be the largest among the ones considered for the reference isomers previously investigated, coinciding with the one used for ACN$^+$ and C1$^+$. The SA-CASSCF calculations were first performed sequentially, using as input guess orbitals for the calculations at a time step $t_i$ the orbitals obtained as output from the previous time step $t_{i-1}$. SA-RASSCF/XMS-RASPT2 calculations were then performed for each geometry starting from such previously obtained initial orbitals, providing the ground/valence-excited states and core-excited/core-ionized states necessary for the simulation of the XAS and XPS spectral features.     

\subsection{Simulation of the XPS and XAS spectral features}
\label{Sec:dyson-oscillator}

  To predict the energy signature of different isomers in the XAS and XPS signals, we used the results from the electronic-structure calculations of Sec.~\ref{Sec:electronicstructure} to calculate the binding energies or transition energies associated with the ionization or excitation of a core electron, as well as the cross sections quantifying the relative contribution of each transition to the resulting XAS or XPS signals. These cross sections are quantified by the associated Dyson norms and oscillator strengths, as detailed below.

\subsubsection{Simulation of the XPS signal}

  For a given molecular structure, the XPS signal \( S(\epsilon_k, \omega_{\mathrm{X}}) \) is modeled as:
\begin{equation}
S(\epsilon, \omega_{\mathrm{X}}) = \sum_{F}^{\text{core ion. states}} \sigma_{IF}(\mathbf{R}_l, \epsilon, \omega_{\mathrm{X}})\, \delta(\hbar\omega_{\mathrm{X}} - \Delta V_{FI}(\mathbf{R}_l) - \epsilon),
\end{equation}
where \( \epsilon \) denotes the energy of the emitted photoelectron, and \( \omega_{\mathrm{X}} \) is the frequency of the ionizing x-ray pulse. The subscripts \( I \) and \( F \) run over the possible states of the initial and final (i.e., core-ionized) molecule, respectively, while \( \mathbf{R}_l \) denotes the nuclear coordinates. $\Delta V_{FI}=  V_F-V_I$  is the binding energy, i.e., the vertical electronic energy between the initial \( I \) and final \( F \) states, and the Dirac $\delta$ ensures energy conservation.

For a given initial and final state, the amplitude of the process, and thus the strength of the associated XPS spectral peak, is quantified by the photoionization cross section
\begin{equation}
\sigma_{IF} \propto | \langle \Psi_I | \boldsymbol{\mu} \cdot \boldsymbol{e} | \Phi_F^k \rangle |^2
\label{eq:dyson}
\end{equation}
in the electric-dipole approximation. In Eq.~(\ref{eq:dyson}), $\boldsymbol{\mu}$ is the electric-dipole operator and $\boldsymbol{e}$ is the unit vector along the polarization direction of the ionizing x-ray pulse. The transition dipole-moment matrix element appearing in Eq.~(\ref{eq:dyson}) is computed between the initial state $\Psi_I$, given by the $N$-electron state obtained from the electronic-structure calculations discussed in the previous subsection, and the final state \( \Phi_F^k \), which consists of the core-ionized ($N–1$)-electron state \( \Psi_F \) also obtained by the electronic-structure calculations of the above subsection, and the state \(\chi^k \) representing the ejected photoelectron with momentum \( \boldsymbol{k} \). Using antisymmetrization and integration over electronic coordinates, one can show that the transition dipole-moment matrix element in \(\sigma_{IF}\) can be written as:
\begin{equation}
\langle \Psi_I | \boldsymbol{\mu} \cdot \boldsymbol{e} | \Phi_F^k \rangle = \langle \psi_{IF}^{\mathrm{D}} | \boldsymbol{\mu} \cdot \boldsymbol{e} | \chi^k \rangle = \int \psi_{IF}^{\mathrm{D}}({\boldsymbol{r}}) \,{\boldsymbol{r}}\cdot \boldsymbol{e} \,\chi^k({r})\, \mathrm{d}\boldsymbol{r},
\end{equation}
where we have defined the Dyson orbital:
\begin{equation}
\psi_{IF}^{\mathrm{D}}(\bm{r}) = \sqrt{N} \int \Psi_I^*(\bm{r}, \bm{r}_2, \dots, \bm{r}_N)\, \Psi_F(\bm{r}_2, \dots, \bm{r}_N)\, \mathrm{d}\bm{r}_2 \dots \mathrm{d}\bm{r}_N.
\end{equation}
To compute the photoelectron cross section, a further simplification consists in noticing that, for high-energy x-ray pulses, the cross section $\sigma_{IF}$ is approximately proportional to the modulus squared of the norm of the Dyson orbital $\psi^{\mathrm{D}}_{IF}(\boldsymbol{r})$, with the photoelectron $\chi^k$ only contributing to an approximately constant multiplication factor. This allows one to calculate $\sigma_{IF}$ neglecting the explicit form of $\chi^k$~\cite{aberg1967,corral2017,grell2015}, i.e., 
\begin{equation}
\sigma_{IF} \propto \left\| \psi_{IF}^{\mathrm{D}} \right\|^2 = \int \left| \psi_{IF}^{\mathrm{D}}(\boldsymbol{r}) \right|^2\, \mathrm{d}\boldsymbol{r}.
\end{equation}
This is a widely used approximation which avoids the explicit treatment of the continuum electron and still provides reliable relative intensities for the simulation of photoelectron spectra~\cite{Chakraborty2024}. Several studies have shown that it introduces only minor deviations in the computed spectral intensities for large frequencies of the ionizing x-ray pulse~\cite{ArbeloGonzalez2016,Mai2018,Polli2010}. This is the approach used for the prediction of the XPS spectral features displayed in Fig.~\crossdocref{fig:XPS_N1s} in the main text.\\

\subsubsection{Simulation of the XAS signal}

  The XAS signal is instead model as:
\begin{equation}
S(\omega) = \sum_{F}^{\text{core exc. states}} \sigma_{IF}(\mathbf{R}_l,\omega_{\mathrm{X}})\, \delta(\hbar\omega_{\mathrm{X}} - \Delta U_{FI}(\mathbf{R}_l)),
\end{equation}
where \( \omega_{\mathrm{X}} \) is the frequency of the x-ray pulse. The subscripts \( I \) and \( F \) now run over the possible states of the initial and final (i.e., core-excited) molecule, respectively, given by the $N$-electron states $\Psi_I$ and $\Psi_F$ obtained from the electronic-structure calculations discussed in the above subsection. $\Delta U_{FI}=  U_F-U_I$  is the vertical excitation energy between the initial \( I \) and final \( F \) states.

For a gas of nonaligned molecules, we quantify the relative strength of the different XAS spectral features by computing the associated oscillator strength:
\begin{equation}
    f_{IF} = \frac{2 m_e}{3 \hbar^2} \Delta U_{FI} \sum_{i=x,y,z}\left| \langle\Psi_F | \mu_i  | \Psi_I \rangle\right|^2,
\end{equation}
where $m_e$ represents the electron mass, $\hbar$ is the reduced Planck constant, and $\mu_i$ is the electric-dipole operator along the $i$ direction, $i \in\{x,y,z\}$. This approach was used for the prediction of the XAS spectral features displayed in Fig.~\crossdocref{fig:XAS fig}.

\section{Theoretical trXAS for the Isonitrile (L2$^+$) structure}
\label{Sec:isonitrile}

\begin{figure}[H]
    \centering
    \includegraphics[width=.5\linewidth]{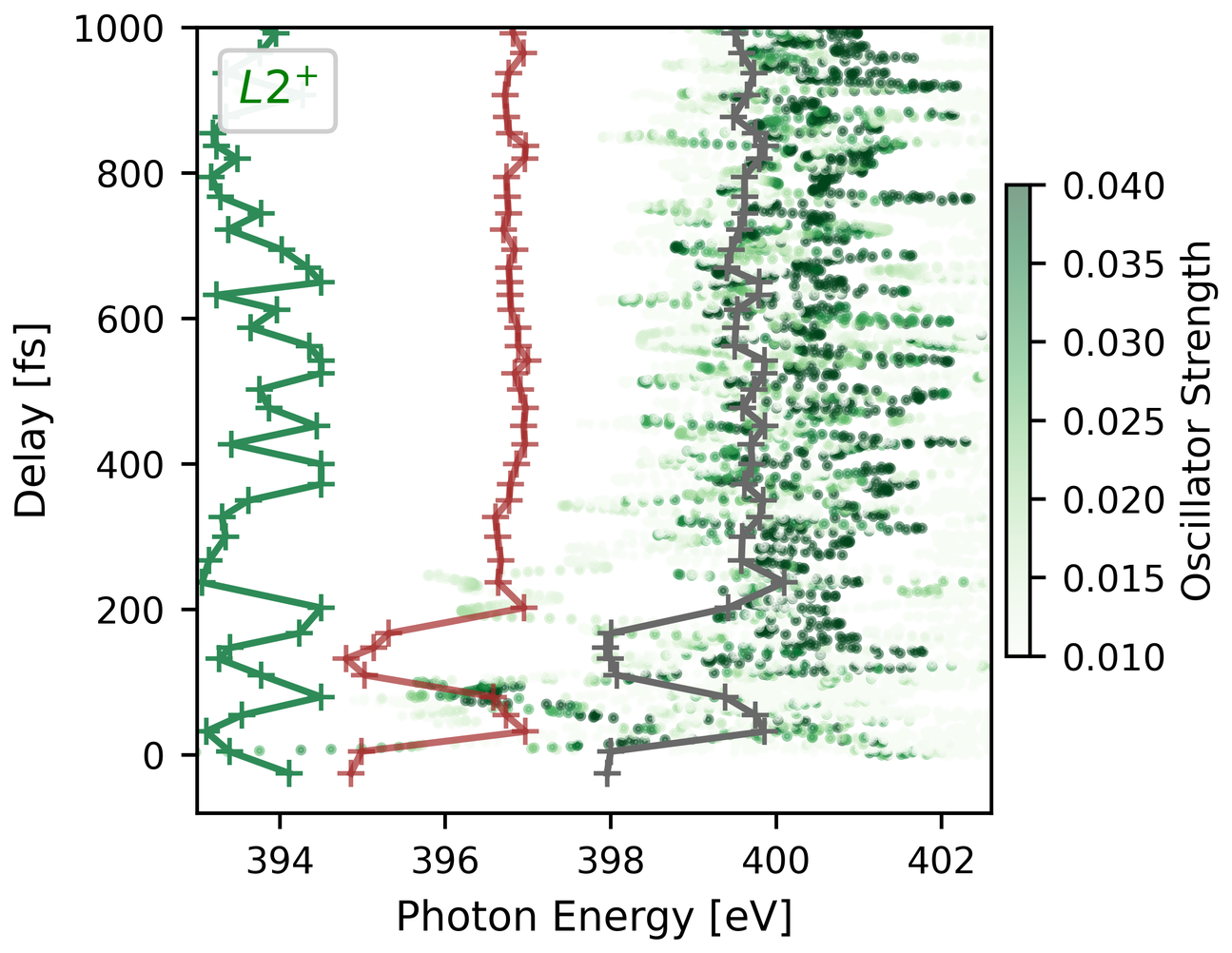}
\caption{\label{fig:trXAS L2} Theoretical trXAS for the trajectory of the L2$^{+}$ isomer, with comparison to Gaussian expected values for experimental data. The region of absorption for this structure is only in the 400~eV area, matching the Gaussian for all structures in gray.}
\end{figure}

The same theoretical trXAS spectra shown in Fig.~\crossdocref{fig:XAS fig} in the main text were also calculated for the L2$^{+}$ isonitrile structure, which can be compared with the experimental spectra in Fig.~\crossdocref{fig:XAS fig}~(b). In Fig.~\ref{fig:trXAS L2}, the expected Gaussian values are plotted with the theoretical trXAS. The L2$^{+}$ trajectory does not absorb at lower photon energies at longer time delays. The region of absorption for this structure is around the 400~eV photon energy, where the ACN$^{+}$, L1$^{+}$, and C2$^{+}$ trajectories also have regions of absorption. Full separation of this structure on its own is therefore not completely possible, but indirect observation of the isomers' time dependence can still be achieved. The trajectory video used for the L2$^{+}$ theoretical trXAS is presented in the Supplemental Material Video S4.

\section{Geometry of neutral and isomer structures}
\label{section:coord}
The following section contains the optimized Cartesian coordinates of the representative structures shown in Fig.~\crossdocref{fig:PES} in the main text. All Cartesian coordinates were optimized at the MP2/aug-cc-pVTZ level of theory. All coordinates are given in \AA ngstr\"oms (\AA). \\ 
\begin{verbatim}
6
ACN neutral structure
C       0.00000000    0.00000000   -1.18273600
H       0.00000000    1.02230000   -1.55306900
H      -0.88533800   -0.51115000   -1.55306900
H       0.88533800   -0.51115000   -1.55306900
C       0.00000000    0.00000000    0.27442100
N       0.00000000    0.00000000    1.44415700
\end{verbatim}

\begin{verbatim}
6
ACN+ structure
C       1.16485500    0.01141600    0.00187500
H       1.56659300    1.02291900    0.03358500
H       1.48662500   -0.53502800   -0.90453400
H       1.49966700   -0.61012700    0.85011400
C      -0.24040500    0.01464200    0.00248400
N      -1.44279800   -0.00487300   -0.00076000
\end{verbatim}

\begin{verbatim}
6
L1+ structure
C       1.30451800    0.00000300    0.00000200
H       1.81907700   -0.94874400   -0.00000800
H       1.81906500    0.94875700   -0.00000800
C      -0.09706000   -0.00000900    0.00003400
N      -1.23433300    0.00000100   -0.00005700
H      -2.24255900    0.00001400    0.00020400
\end{verbatim}

\begin{verbatim}
6
C1+ structure
C       0.73217500    0.31869200   -0.01138600
H       1.78641000    0.53502900   -0.07230900
C      -0.56795300    0.56127300   -0.01116100
N      -0.14269400   -0.76628500    0.10852800
H      -0.29735100   -1.59040100   -0.47961900
H      -1.47552800    1.13957300   -0.07248300
\end{verbatim}

\begin{verbatim}
6
C2+ structure
C      -0.89782900   -0.19163000   -0.00002400
H      -1.35781300   -0.41673600    0.95143700
H      -1.36064800   -0.41383600   -0.95079000
C       0.80928800   -0.33631200   -0.00052600
N       0.23452800    0.72364600    0.00038100
H       1.60800600   -1.06729000   -0.00001000
\end{verbatim}

\begin{verbatim}
6
C3+ structure
C      -0.87999400   -0.15005800    0.00003600
H      -1.34509200   -0.40730800    0.94140000
H      -1.34289700   -0.40588400   -0.94277300
C       0.23897400    0.81695500    0.00019100
N       0.72235500   -0.31291100   -0.00002200
H       1.47762000   -0.99781100    0.00016800
\end{verbatim}

\begin{verbatim}
6
L2+ structure
C       1.23246600   -0.00000100    0.00002900
H       1.71480600    0.96185900   -0.00004400
H       1.71480300   -0.96186100   -0.00004400
H      -2.33651400   -0.00000400    0.00006000
N      -0.13145900    0.00000100   -0.00001500
C      -1.26128000    0.00000000   -0.00000800
\end{verbatim}

\clearpage
\bibliographystyle{apsrev4-2}
\bibliography{Bibliography}